\documentclass[
    aps,
    prl,
    reprint,
    superscriptaddress,
    footinbib,
    longbibliography
]{revtex4-2}
\usepackage{graphicx}
\usepackage{amsmath,amssymb}
\usepackage[
  colorlinks,
  bookmarks=false,
  bookmarksnumbered=true,
  bookmarksopen=false,
  bookmarksdepth=subsection,
  linkcolor=blue,
  anchorcolor=blue,
  citecolor=blue
]{hyperref}

\begin{document}

\title{Long-Range Non-Heisenberg Interaction between Resonant Magnetic Impurities in Nodal $d$-Wave Superconductors}

\author{Yufei Zhu}
\email{zyfphy@gmail.com}
\affiliation{Wilczek Quantum Center, Shanghai Institute for Advanced Studies, Shanghai 201315, China}
\affiliation{Shanghai Branch, Hefei National Laboratory, Shanghai 201315, China}

\begin{abstract}
We identify a resonant-scattering mechanism by which the interaction between two magnetic impurities in a nodal $d$-wave superconductor weakens with distance yet remains non-Heisenberg at leading order.
At zero-energy resonance, local scattering grows stronger as the hybridization energy $w_R$ falls, offsetting the decay of intersite propagation.
Repeated scattering thus sustains higher angular harmonics of order $w_R$ at $T=0$ or fixed $T/w_R$.
At resonance, parallel and antiparallel states can be degenerate even though rotating one moment by $\pi/2$ costs free energy of order $w_R$.
Near resonance in a two-dimensional host with normal-state particle-hole asymmetry, we derive the universal finite-temperature scaling function for the angular free-energy difference.
Despite the gapless continuum, only two hybridized modes enter at leading order.
For detuned pairs, three resonance energies fix the leading antiparallel stiffness without host parameters.
Tight-binding calculations confirm the scaling and the predicted positive stiffness where a bilinear fit to the collinear free energies implies instability.
\end{abstract}

\maketitle

\emph{Introduction.--} 
In a spin-rotation-invariant superconductor, the bilinear Ruderman-Kittel-Kasuya-Yosida (RKKY) interaction between local moments follows from weak exchange scattering~\cite{Aristov1997RKKY,Henelius2000PhaseGlass}.
Two moments can interact weakly simply because they are far apart, even when each scatters quasiparticles strongly.
In a two-dimensional nodal $d$-wave superconductor, strong impurity scattering can produce resonances near zero energy~\cite{Balatsky1995VBS,Salkola1997MagneticMoments,Balatsky2006Review}.
The same gapless quasiparticle continuum that broadens these resonances at finite energy also mediates their hybridization~\cite{Zhu2003TwoImpurities,Andersen2003MultipleImpurities}.

We ask whether hybridized resonances determine the leading angular free energy in this gapless continuum and whether large separation $R$ restores bilinear exchange. A single quasiparticle round trip generates only bilinear exchange, whereas higher angular harmonics require additional round trips, each suppressed by $R^{-2}$ at fixed off-resonant exchange. At zero-energy resonance, however, increasing $R$ lowers the hybridization energy $w_R$. At this lower energy, stronger scattering in the spin-selective resonant channels offsets the decay of intersite propagation.

In this Letter, we derive the leading angular free energy to all orders in intersite scattering. For a two-dimensional host with normal-state particle-hole asymmetry, the full Matsubara sum yields a universal finite-temperature scaling function determined by just two hybridized modes. Remarkably, at fixed $T/w_R$, the interaction remains non-Heisenberg at leading order even as its scale $w_R$ decays as $1/(R\ln R)$ away from internodal cancellations. For detuned pairs, heating can make parallel alignment lower in free energy while the antiparallel stiffness remains positive. A bilinear fit to the collinear free energies then predicts the opposite sign. Three isolated-impurity and collinear-dimer resonance energies instead fix the leading stiffness without host parameters. We test these predictions in a tight-binding lattice and relate the stiffness to transverse-field canting.

\emph{Universal magnetic free-energy scaling.--} We consider a two-dimensional nodal $d$-wave superconductor with SU(2) spin-rotation symmetry. In the time-reversed-hole basis $\Psi_{\mathbf k}=(c_{\mathbf k\uparrow},c_{\mathbf k\downarrow},c^\dagger_{-\mathbf k\downarrow},-c^\dagger_{-\mathbf k\uparrow})^{\mathsf T}$, the clean Bogoliubov-de Gennes (BdG) Hamiltonian factorizes as $\mathcal H_{\mathbf k}=h_{\mathbf k}\otimes\sigma_0$, with
\begin{equation}
h_{\mathbf k}
=\begin{pmatrix}
\xi_{\mathbf k} & \Delta_{\mathbf k}\\
\Delta_{\mathbf k}^* & -\xi_{\mathbf k}
\end{pmatrix}.
\label{eq:bdgBlock}
\end{equation}
Here $\xi_{\mathbf k}$ is measured from the chemical potential and $\Delta_{\mathbf k}$ is the pairing potential. We keep $\Delta_{\mathbf k}$ fixed as we introduce the impurities and rotate their moments. We assume an inversion-symmetric host, $h_{-\mathbf k}=h_{\mathbf k}$. For a time-reversal-invariant, single-component gap, we choose a gauge in which $\Delta_{\mathbf k}$ is real. The Pauli matrices $\boldsymbol\tau$ and $\boldsymbol\sigma$ act in Nambu and spin space, respectively, and we set $\hbar=k_B=1$. At temperature $T$, the fermionic Matsubara frequencies are $\omega_n=(2n+1)\pi T$. The clean real-space Green's function is $G_{\mathbf R}(z)=\int_{\mathrm{BZ}}\frac{d^2k}{(2\pi)^2}e^{i\mathbf k\cdot\mathbf R}(z-h_{\mathbf k})^{-1}$, where $z$ is a complex frequency. For impurity positions $\mathbf r_1$ and $\mathbf r_2$, write $\mathbf R=\mathbf r_1-\mathbf r_2$ and $R=|\mathbf R|$.

For a $d$-wave pairing potential whose local anomalous term cancels upon momentum integration, we obtain
\begin{equation}
\begin{aligned}[b]
G_{\mathbf0}(i\omega)
&=-\int_{\mathrm{BZ}}\!\frac{d^2k}{(2\pi)^2}
\frac{i\omega\tau_0+\xi_{\mathbf k}\tau_z+\Delta_{\mathbf k}\tau_x}
{\omega^2+\xi_{\mathbf k}^2+\Delta_{\mathbf k}^2}\\
&\equiv-i\gamma(\omega)\tau_0-b(\omega)\tau_z.
\end{aligned}
\label{eq:localCancellation}
\end{equation}
We consider a particle-hole-asymmetric normal-state density of states with nonzero static on-site normal response $b_0 \equiv b(0) \neq 0$.

\begin{figure}[t!]
\includegraphics[width=\columnwidth]{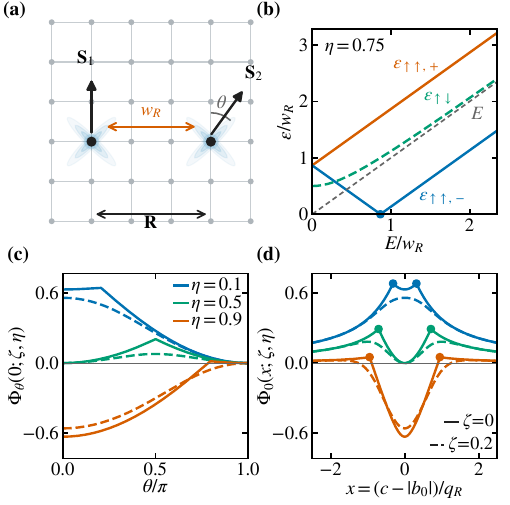}
\caption{(a) Two magnetic impurities in a nodal superconductor. (b)--(d) Two-mode scaling limits. (b) Collinear mode energies versus the isolated resonance energy $E$ (gray diagonal) in units of $w_R$ for $\eta=0.75$. The dot marks where the lower parallel mode reaches zero. (c) Angular free energy at $x=0$. (d) Parallel minus antiparallel free energy versus detuning. Positive values favor antiparallel alignment. Dots mark zero-temperature maxima. Panels (c),(d) share the legends for $\eta$ and $\zeta=T/w_R$.}
\label{fig:resonantExchange}
\end{figure}

Two classical moments of equal magnitude couple through the local BdG potential matrix $V_i=M\mathbf S_i\cdot\boldsymbol\sigma\tau_0$, where $M>0$ is the exchange strength and the unit vectors satisfy $\mathbf S_1\cdot\mathbf S_2=\cos\theta$, as shown schematically in Fig.~\ref{fig:resonantExchange}(a). Writing $c=M^{-1}$, the inverse isolated-impurity $T$ matrix is
\begin{equation}
T_i^{-1}(i\omega_n)
=i\gamma(\omega_n)+b(\omega_n)\tau_z
+c\mathbf S_i\cdot\boldsymbol\sigma.
\label{eq:tmatrix}
\end{equation}
At zero frequency, $b_0\tau_z$ shifts the electron and hole entries of $T_i^{-1}(0)$ oppositely, giving eigenvalues $\pm b_0 \pm c$. A nonzero $b_0$ thus allows a spin-selective zero-energy resonance at finite exchange, $c = |b_0|$.
Only scattering processes involving both impurities contribute to their interaction. Factoring out the two single-impurity determinants gives the connected determinant over Nambu and spin space
\begin{equation}
\begin{aligned}[b]
D_\theta(i\omega_n)
=\det_{\mathrm{N,s}}
\bigl[1&-T_1(i\omega_n)G_{\mathbf R}(i\omega_n)\\
&\times T_2(i\omega_n)G_{-\mathbf R}(i\omega_n)\bigr].
\end{aligned}
\label{eq:connected}
\end{equation}
Here $G_{\mathbf R}$ and $G_{-\mathbf R}$ describe propagation between the same two sites in opposite directions. The connected grand potential is $\Omega_R(\theta;T)=-(T/2)\sum_n\ln D_\theta(i\omega_n)$, where the factor $1/2$ removes Nambu doubling. We evaluate the free-energy difference at angle $\theta$ relative to antiparallel alignment. Thus we obtain
\begin{equation}
\Omega_R(\theta;T)-\Omega_R(\pi;T)
=-T\sum_{n=0}^{\infty}\operatorname{Re}\ln
\frac{D_\theta(i\omega_n)}{D_\pi(i\omega_n)}.
\label{eq:freeEnergy}
\end{equation}
To characterize the low-frequency scales entering Eq.~\eqref{eq:freeEnergy} at large separation, we introduce the static intersite propagator $G_{\mathbf R}(0)\equiv\lim_{\omega\to0^+}G_{\mathbf R}(i\omega)$.
Inversion symmetry gives $G_{\mathbf R}(0)=G_{-\mathbf R}(0)$ and cancels the sine part of the Fourier integral. In this limit, the BdG structure yields the Hermitian, traceless matrix $G_{\mathbf R}(0)=-b_R(0)\tau_z-f_R(0)\tau_x$, where $b_R(0)$ and $f_R(0)$ arise from $\xi_{\mathbf k}$ and $\Delta_{\mathbf k}$, respectively. We define the total intersite propagation amplitude $q_R = \sqrt{b_R(0)^2 + f_R(0)^2}$ and the intersite normal-propagation weight $\eta_R = b_R(0)^2/q_R^2 \in [0,1]$, with anomalous weight $1-\eta_R$. Each node at $\xi_{\mathbf k}=\Delta_{\mathbf k}=0$ contributes a $1/R$ term with spatial phase $e^{i\mathbf k\cdot\mathbf R}$. We consider separations where interference among nodes does not cancel the leading $1/R$ decay of $q_R$. For the two-dimensional point nodes considered here, the dispersion is Dirac-like in the two momentum directions, giving a density of states proportional to energy. The local coefficient obeys $\gamma(\omega)=A\omega\ln(\Lambda/\omega)[1+o(1)]$ as $\omega/\Lambda\to0^+$, where $A>0$ is a nonuniversal coefficient fixed by the low-energy nodal density of states, and $\Lambda$ is an ultraviolet energy scale.
The hybridization energy $w_R$ is the low-frequency solution of $\gamma(w_R) = q_R$, where the local nodal response balances intersite propagation. For a fixed host and angle $\theta$, we take $R\to\infty$ while tuning $c$ and $T$ to keep the scaled detuning $x=(c-|b_0|)/q_R$ and the scaled temperature $\zeta=T/w_R>0$ fixed.

Equation~\eqref{eq:tmatrix} gives two pairs of eigenvalues of $T_i^{-1}(0)$, $\pm xq_R$ and $\pm(2|b_0|+xq_R)$. At fixed $x$ and $|b_0|\gg q_R$, only the first pair contributes to the leading low-energy hybridization. The corresponding electron and hole components carry opposite spin projections along the local moment. Normal propagation connects like components with spin-overlap magnitude $\cos(\theta/2)$, whereas anomalous propagation connects electron and hole components with overlap magnitude $\sin(\theta/2)$. Hybridization between the two impurities gives four resonant levels in opposite-energy pairs, leaving two nonnegative modes.
At large separation, the $\ln(\Lambda/w_R)$ factor in $\gamma(w_R)=q_R$ extends the hybridization timescale $w_R^{-1}$ logarithmically beyond the nodal quasiparticle transit time across $\mathbf R$. Throughout any fixed window in $\omega/w_R$, intersite propagation is therefore static to leading order, while the scaled local response becomes linear in frequency, $\gamma(\omega)/q_R = \omega/w_R + o(1)$.
For $\omega\gg w_R$, the round-trip amplitude in Eq.~\eqref{eq:connected} is at most of order $(w_R/\omega)^2$, so widening the window makes the remaining contribution to Eq.~\eqref{eq:freeEnergy} arbitrarily small in units of $w_R$ (see Secs.~B.2--B.3 and D.2 of the Supplemental Material~\cite{SupplementaryMaterial}, hereafter SM). The two modes therefore yield $\Omega_R(\theta;\zeta w_R)-\Omega_R(\pi;\zeta w_R)=w_R\Phi_\theta(x;\zeta,\eta_R)+o(w_R)$, with universal scaling function
{\postdisplaypenalty=10000
\begin{equation}
\Phi_\theta(x;\zeta,\eta)
=\zeta\ln\frac{\cosh^2[m_0/(2\zeta)]}
{\cosh[m_+/(2\zeta)]\cosh[m_-/(2\zeta)]},
\label{eq:thermalAngularFreeEnergy}
\end{equation}
where $m_\pm=\bigl|\sqrt{x^2+(1-\eta)\sin^2(\theta/2)}\pm\sqrt\eta\cos(\theta/2)\bigr|$ and $m_0=\sqrt{x^2+1-\eta}$, with $x$, $\zeta$, and $\eta$ denoting the scaled detuning, scaled temperature, and normal-propagation weight, respectively.} At $\eta=\eta_R$, the leading nonnegative mode energies are $w_Rm_\pm$, which coincide at $w_Rm_0$ for antiparallel moments. Equation~\eqref{eq:thermalAngularFreeEnergy} is the central result of this work. At fixed normal-propagation weight, different hosts share the same scaling function $\Phi_\theta$. In a fully gapped $s$-wave host, the deep Yu-Shiba-Rusinov levels of two identical impurities have the same angular dependence as $m_\pm$~\cite{Mishra2021YSRQubit}. In the nodal host, the two hybridized resonances fully account for the leading equilibrium angular free-energy difference despite the gapless continuum.

Thus $\Phi_0>0$ favors antiparallel alignment, $\Phi_0<0$ favors parallel alignment, and $[\Omega_R(0;T)-\Omega_R(\pi;T)]/w_R=\Phi_0(x;\zeta,\eta_R)+o(1)$. In the zero-temperature limit, we have $\Phi_\theta(x;0,\eta)=m_0-(m_++m_-)/2$, which for parallel moments gives
\begin{equation}
\Phi_0(x;0,\eta)=\sqrt{x^2+1-\eta}-\max(|x|,\sqrt\eta).
\label{eq:exchangeFunction}
\end{equation}
At zero temperature, parallel alignment has the lower free energy only when normal propagation dominates ($\eta>1/2$) and $|x|<\sqrt{2\eta-1}$. Beyond this threshold, a nonzero anomalous amplitude favors antiparallel alignment.
Because the leading angular minimum is always attained at a collinear endpoint (see Sec.~D.3 of the SM~\cite{SupplementaryMaterial}), tuning the impurity strength switches the preferred alignment whenever $1/2<\eta<1$. Moreover, at any positive scaled temperature where the collinear states are degenerate, both have positive angular curvature and every intermediate orientation costs free energy.

At resonance with equal propagation weights ($x=0$, $\eta=1/2$), both collinear states have two leading modes at $w_R/\sqrt{2}$, whereas $\theta=\pi/2$ yields modes at $0$ and $w_R$. Since each mode of energy $\varepsilon$ contributes $-\varepsilon/2$ at $T=0$, rotating one moment to a right angle costs $(1/\sqrt{2}-1/2)w_R+o(w_R)$ [Fig.~\ref{fig:resonantExchange}(c)]. Thus, even in a spin-rotation-symmetric host, resonant scattering induces leading-order non-Heisenberg angular dependence: a bilinear exchange $J\mathbf S_1\cdot\mathbf S_2$ fitted to the degenerate collinear states gives $J=0$ and predicts zero rotation cost.

\begin{figure}[t!]
\includegraphics[width=\columnwidth]{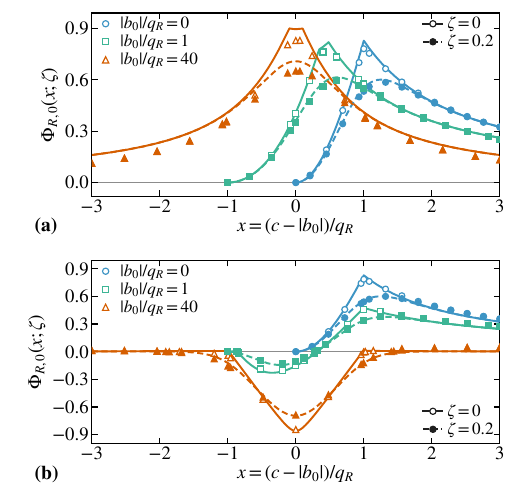}
\caption{Collinear free-energy difference for (a) the axial separation $\mathbf R/a=(161,0)$ ($\eta_R=0.0099$) and (b) the near-diagonal separation $\mathbf R/a=(161,160)$ ($\eta_R=0.9830$), where $a$ is the lattice spacing and both weights refer to $|b_0|/q_R=40$. The ordinate is $\Phi_{R,0}(x;\zeta)\equiv[\Omega_R(0;T)-\Omega_R(\pi;T)]/w_R$ with $\zeta=T/w_R$. Solid ($\zeta=0$) and dashed ($\zeta=0.2$) curves give the symmetric limit (blue), the four-mode result in Eq.~\eqref{eq:fourModeFreeEnergy} (green), and Eq.~\eqref{eq:thermalAngularFreeEnergy} (orange). Open ($\zeta=0$) and filled ($\zeta=0.2$) symbols give the full tight-binding results. Positive (negative) $\Phi_{R,0}$ favors antiparallel (parallel) alignment.}
\label{fig:tbScaling}
\end{figure}

\emph{Resonance hybridization.--} In the parallel and antiparallel limits, the resonance spectrum entering Eq.~\eqref{eq:thermalAngularFreeEnergy} follows from the two-site blocks with isolated-resonance energy $E=|x|w_R+o(w_R)$,
\begin{equation}
\begin{aligned}[b]
H_{\uparrow\uparrow}&=\begin{pmatrix}
E&w_R\sqrt\eta\\
w_R\sqrt\eta&E
\end{pmatrix},\\
H_{\uparrow\downarrow}&=\begin{pmatrix}
E&w_R\sqrt{1-\eta}\\
w_R\sqrt{1-\eta}&-E
\end{pmatrix}.
\end{aligned}
\label{eq:limitingMatrices}
\end{equation}
The two components of each block are the resonance amplitudes on the two impurity sites. For parallel moments, normal propagation splits the two isolated levels at $+E$, whereas for antiparallel moments, anomalous propagation mixes levels at $+E$ and $-E$. Including the particle-hole partners yields two nonnegative parallel energies $\varepsilon_{\uparrow\uparrow,\pm}=|E\pm w_R\sqrt\eta|+o(w_R)$ and a doubly degenerate antiparallel mode $\varepsilon_{\uparrow\downarrow}=\sqrt{E^2+w_R^2(1-\eta)}+o(w_R)$, as shown in Fig.~\ref{fig:resonantExchange}(b). For branches whose scaled energies stay away from zero, the poles of the analytically continued two-impurity $T$ matrix have real parts (pole centers) that differ from these leading energies by $o(w_R)$ and half-widths of $o(w_R)$ (see Sec.~C.2 of the SM~\cite{SupplementaryMaterial}).

At $T=0$, anomalous mixing raises both mode energies above $E$, lowering the antiparallel energy relative to uncoupled impurities. Normal splitting leaves the sum of the parallel mode energies at $2E$ until the lower signed branch crosses zero at $|x|=\sqrt\eta$. Closer to resonance, the summed mode energies become $2w_R\sqrt\eta>2E$, lowering the parallel energy. Parallel alignment wins only when this gain exceeds that from anomalous mixing [Eq.~\eqref{eq:exchangeFunction}]. A similar competition occurs in gapped dimers~\cite{Yao2014Exchange,Hoffman2015TwoMagnetic}. Near the parallel level crossing, thermal occupation of the lower mode rounds the cusps in $\Phi_0$ and can reverse the preferred alignment [Fig.~\ref{fig:resonantExchange}(d)].

\emph{Lattice realization and crossover.--} We test Eq.~\eqref{eq:thermalAngularFreeEnergy} using $\xi_{\mathbf k}=-2t(\cos k_x+\cos k_y)-4t'\cos k_x\cos k_y-\mu$ and $\Delta_{\mathbf k}=\frac{\Delta_0}{2}(\cos k_x-\cos k_y)$ in lattice units. For each separation in Fig.~\ref{fig:tbScaling}, varying $t'$ at $\mu=0$ and $\Delta_0=0.4t$ tunes $|b_0|/q_R$ at nearly constant $\eta_R$. Nonzero $t'$ breaks normal-state particle-hole symmetry without moving the nodes or changing their velocities ($v_F/v_\Delta=10$), while diagonal reflection cancels the local anomalous term. Integrating the clean Green's functions over the full Brillouin zone at each frequency, we evaluate Eqs.~\eqref{eq:connected} and \eqref{eq:freeEnergy} without fitting. Nodal anisotropy and internodal interference favor anomalous propagation along the axis and normal propagation near the diagonal (Sec.~C.1 of the SM~\cite{SupplementaryMaterial}), so at $|b_0|/q_R=40$ the axial pair favors antiparallel alignment near resonance and the near-diagonal pair favors parallel alignment. Finite separation shifts the reversal points in Fig.~\ref{fig:tbScaling}(b), and the logarithm in $\gamma(\omega)$ slows convergence.

In Fig.~\ref{fig:tbScaling}(b), however, reducing $|b_0|/q_R$ from $40$ to $1$ reverses the preferred collinear alignment from parallel to antiparallel over a range of positive detunings, even though normal propagation still dominates. When $|b_0|$ becomes comparable to $q_R$, the second pair of eigenvalues of $T_i^{-1}(0)$ is also of order $q_R$ at fixed $x$. Intersite propagation can then mix the two local pairs at leading order. The zero-frequency two-site inverse scattering matrix has diagonal blocks $T_i^{-1}(0)$ and off-diagonal blocks $-G_{\pm\mathbf R}(0)$. The eigenvalues of this matrix multiplied by $-w_R/q_R$ form four pairs of effective energies $\pm\varepsilon_{\theta j}$ ($\varepsilon_{\theta j}\ge 0$). At large separation with $|b_0|/q_R$ and $\zeta=T/w_R$ finite, these four nonnegative modes determine the leading angular free-energy difference in units of $w_R$ (see Secs.~C.3 and D.2 of the SM~\cite{SupplementaryMaterial}),
\begin{equation}
\begin{aligned}[b]
&\frac{\Omega_R(\theta;T)-\Omega_R(\pi;T)}{w_R}\\
&\quad=\zeta\sum_{j=1}^{4}\ln
\frac{\cosh[\varepsilon_{\pi j}/(2T)]}
     {\cosh[\varepsilon_{\theta j}/(2T)]}+o(1).
\end{aligned}
\label{eq:fourModeFreeEnergy}
\end{equation}
For antiparallel moments, normal propagation can now mix a near-resonant level on one impurity with a level of opposite sign from the second local pair on the other, lowering the antiparallel free energy enough to reverse the collinear preference across this detuning interval. At fixed $c/q_R$, the leading angular free energy approaches the particle-hole-symmetric result as $|b_0|/q_R\to 0$. In this limit, the normal and anomalous amplitudes enter only through $q_R$, and antiparallel alignment minimizes the leading free energy for $c/q_R>0$. Conversely, at fixed nonzero $b_0$ and finite $x$ and $\zeta$, increasing the separation sends $q_R/|b_0|\to 0$ and decouples the second local pair. The ratio $|b_0|/q_R$ then drops out of the leading normalized angular free energy, and Eq.~\eqref{eq:fourModeFreeEnergy} reduces to Eq.~\eqref{eq:thermalAngularFreeEnergy}. Adding identical local scalar potentials preserves $\Phi_\theta$ with a redefined detuning whenever only one resonant subspace enters the low-energy window (see Sec.~C.3 of the SM~\cite{SupplementaryMaterial}).

\begin{figure}[t!]
\includegraphics[width=\columnwidth]{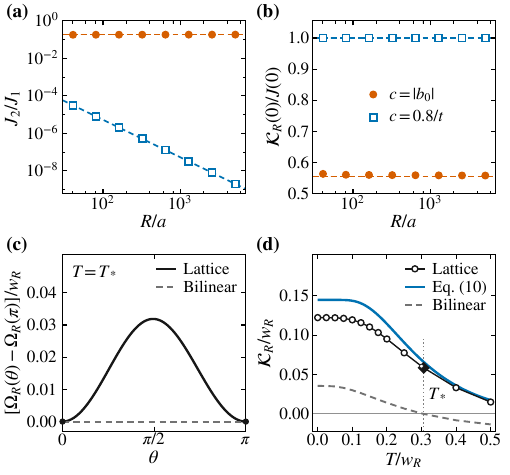}
\caption{Breakdown of bilinear exchange in a fixed host ($t'=-0.2t$, $\mu=0$, $\Delta_0=0.4t$). (a),(b) Axial pairs $\mathbf R/a=(4\ell+1,0)$ at $T=0$, on resonance ($c=|b_0|$, circles) and off resonance ($c=0.8/t$, squares). Dashed lines give the asymptotes. (a) Harmonic ratio $J_2/J_1$ approaches $0.1880$ at resonance and falls as $0.0526(a/R)^2$ off resonance. (b) Antiparallel stiffness $\mathcal K_R(0)$ relative to the collinear fit $J(0)$ approaches $5/9$ at resonance and unity off resonance. (c),(d) Detuned pair at $\mathbf R/a=(51,42)$, $x=0.5$, $\eta_R=0.551$. (c) Angular free energy relative to antiparallel alignment at the collinear crossing $T_*=0.306w_R$ of the full lattice model. (d) Antiparallel stiffness from the lattice determinant (circles, diamond at $T_*$) and Eq.~\eqref{eq:spectralStiffness} with independently calculated pole centers (blue). Dashed lines in (c),(d) give the bilinear fits to the collinear free energies.}
\label{fig:canting}
\end{figure}

\emph{Nodal spatial dependence.--} To determine whether large separation restores bilinear exchange in a fixed host ($T=0$ or fixed $\zeta=T/w_R>0$), we expand $\Omega_R(\theta;T)$ in harmonics $J_n\cos(n\theta)$. Since $G_{\mathbf0}$ is spin independent and $(\mathbf S_i\cdot\boldsymbol\sigma)^2=1$, the exact $T_i$ is at most linear in $\mathbf S_i\cdot\boldsymbol\sigma$. One round trip in $\ln D_\theta$ [Eq.~\eqref{eq:connected}] therefore yields only the first harmonic, whereas the $n$th requires at least $n$. Away from resonance (fixed $c\ne|b_0|$), $T_i$ stays bounded, so each round trip brings two $O(1/R)$ propagators while the nodal transit-time frequency window supplies one further factor of $1/R$, giving $J_n=O(R^{-2n-1})$ for fixed $n$. For the off-resonant axial pairs in Fig.~\ref{fig:canting}(a), $J_1\propto R^{-3}$ and $J_2\propto R^{-5}$ (Sec.~D.5 of the SM~\cite{SupplementaryMaterial}), consistent with the $R^{-3}$ decay of weak-exchange theory~\cite{Henelius2000PhaseGlass}.

Zero-energy resonance ($c=|b_0|$) breaks this distance hierarchy. As separation grows, the impurities hybridize at progressively lower energies: for $q_R\sim\kappa_2/R$ (with $R$ in microscopic length units), the nodal logarithm gives $w_R\sim\kappa_2/(AR\ln R)$. At this lower energy, the resonant eigenvalues of $T_i(iw_R)$ grow in magnitude as $1/\gamma(w_R)=1/q_R$ to leading order [Eq.~\eqref{eq:tmatrix}], offsetting $\|G_{\mathbf R}(iw_R)\|\sim q_R$ so $1/R$ no longer controls the expansion in round trips at $\omega\sim w_R$.

Equation~\eqref{eq:thermalAngularFreeEnergy} shows which harmonics survive at $x=0$. At $T=0$, it gives $J_n/w_R=\cos(n\theta_c)/[\pi(n^2-1/4)]+o(1)$ for fixed $n\geq1$, where $\theta_c=2\arcsin\sqrt{\eta_R}$ is the angle at which the lower mode $m_-$ vanishes. At fixed $\zeta>0$, the prefactor of $\cos(n\theta_c)$ stays positive (Sec.~D.5 of the SM~\cite{SupplementaryMaterial}). Since $\cos(2\theta_c)$ and $\cos(4\theta_c)$ cannot vanish simultaneously, at least one even harmonic has an amplitude of order $w_R$ for every $\eta_R$. Reversing either moment changes the sign of a bilinear exchange term but leaves this harmonic unchanged.

For the axial pairs in Fig.~\ref{fig:canting}(a), the second harmonic at resonance decays as $1/(R\ln R)$, more slowly than the first harmonic off resonance ($R^{-3}$). At $R=5121a$ ($T=0$), the lattice calculation gives $J_2/J_1=0.184$ at resonance versus $2.0\times10^{-9}$ at $c=0.8/t$. At fixed nonzero $T$, increasing $R$ eventually takes the pair outside the scaling regime.

In graphene, resonant scalar scatterers on opposite sublattices yield a similar $1/(R\ln R)$ interaction~\cite{Shytov2009Graphene,LeBohec2014Graphene}, and strong potential scattering can extend the range of perturbative magnetic exchange~\cite{Agarwal2017GrapheneExchange}. By contrast, low-energy propagation in a fully gapped $s$-wave host decays exponentially~\cite{Yao2014Exchange}, even when near-zero-energy resonances invalidate the lowest-order expansion in impurity chains~\cite{Schecter2016Chain}.

\emph{Spectroscopic and magnetic response.--} A positive curvature of the angular free energy produces a restoring torque against small canting from antiparallel alignment. The torque conjugate to $\delta=\pi-\theta$ is $-\mathcal K_R\delta$ to linear order, with angular stiffness $\mathcal K_R=\left.\partial_\theta^2\Omega_R\right|_{\theta=\pi}$. The collinear free energies give $J(T)=[\Omega_R(0;T)-\Omega_R(\pi;T)]/2=J_1+J_3+\cdots$. Even harmonics drop out of $J(T)$ yet contribute to $\mathcal K_R$. A bilinear fit predicts $\mathcal K_R=J$. At resonance and $T=0$, equal weights give $J=0$ to leading order but $\mathcal K_R=w_R/(4\sqrt2)+o(w_R)$. For the resonant axial pairs at $T=0$ ($\eta_R\to1/101$), $J$ remains of order $w_R$, yet $\mathcal K_R/J\to5/9$. At fixed off-resonant exchange, this ratio tends to unity [Fig.~\ref{fig:canting}(b)].

For a detuned pair in the two-mode scaling regime, three resolved pole centers fix the leading antiparallel stiffness at a given temperature without separate knowledge of $w_R$, $\eta_R$, or $x$. The isolated-impurity resonance at $E$ provides a common reference for the antiparallel mode $\varepsilon_{\uparrow\downarrow}$ and the upper parallel branch $\varepsilon_{\uparrow\uparrow,+}$ at the same exchange strength. To leading order, the squared anomalous and normal couplings are $\varepsilon_{\uparrow\downarrow}^2-E^2$ and $(\varepsilon_{\uparrow\uparrow,+}-E)^2$, respectively [Eq.~\eqref{eq:limitingMatrices}]. The curvature of Eq.~\eqref{eq:thermalAngularFreeEnergy} at $\theta=\pi$ and fixed $x$, $\zeta$, and $\eta_R$ gives
\begin{equation}
\begin{aligned}[b]
\mathcal K_R(T)
={}&\frac{\varepsilon_{\uparrow\downarrow}^2-E^2}{4\varepsilon_{\uparrow\downarrow}}
\tanh\frac{\varepsilon_{\uparrow\downarrow}}{2T}\\
&-\frac{(\varepsilon_{\uparrow\uparrow,+}-E)^2}{8T}
\operatorname{sech}^2\frac{\varepsilon_{\uparrow\downarrow}}{2T}+o(w_R).
\end{aligned}
\label{eq:spectralStiffness}
\end{equation}
Under small canting $\delta$, weakening anomalous mixing lowers the mean energy of the two modes, raising the free energy to give the positive stiffness in the first term of Eq.~\eqref{eq:spectralStiffness}. Simultaneously, normal propagation splits the degenerate modes, lowering the free energy at finite temperature and reducing the restoring torque via the second term.

For the detuned tight-binding pair in Fig.~\ref{fig:canting}(c), $J=0$ at the collinear crossing $T_*$, yet a right-angle rotation still costs free energy. Just above $T_*$, parallel alignment has the lower free energy ($J<0$), but the antiparallel state remains locally stable [Fig.~\ref{fig:canting}(d)]. With the three independently calculated lattice pole centers and no fitted parameters, Eq.~\eqref{eq:spectralStiffness} predicts that the stiffness remains positive through the crossing (Sec.~C.4 of the SM~\cite{SupplementaryMaterial}).

A weak transverse field $B_{\mathrm{ext}}$ cants two equal moments symmetrically away from a locally stable antiparallel state. For moments confined near antiparallel alignment, the zero-field canting slope and known moment magnitude $\mu_s$ give the total restoring stiffness. Subtracting the independently determined background stiffness $\mathcal K_0$ due to anisotropy and direct exchange gives $\mathcal K_R(T)=\mu_s/(d\delta/dB_{\mathrm{ext}})_{B_{\mathrm{ext}}=0}-\mathcal K_0$. In gapped superconductors, tunneling spectroscopy can resolve hybridized impurity bound states~\cite{Ruby2018Dimers} and probe the relative alignment of impurity moments~\cite{Flatte2000PairSpectrum,Choi2018Ordering}. Angle-sensitive tunneling between Yu-Shiba-Rusinov states has been demonstrated~\cite{Huang2021SpinTunneling}, suggesting a route to compare canting measurements directly with Eq.~\eqref{eq:spectralStiffness}. This comparison concerns effectively classical moments for which Kondo screening is negligible on the temperature and hybridization energy scales~\cite{Fritz2004Pseudogap}.

\emph{Conclusion and discussion.--} At zero-energy resonance, increasing the impurity separation at $T=0$ or fixed $T/w_R$ weakens the interaction without restoring a bilinear angular dependence.
Even inside a gapless quasiparticle continuum, large-distance resonant scattering in a particle-hole-asymmetric two-dimensional nodal host reduces the leading finite-temperature angular free energy to a universal two-mode form with $O(w_R)$ non-Heisenberg angular dependence. For detuned pairs, heating can reverse the preferred alignment from antiparallel to parallel while the antiparallel state remains locally stable. A bilinear exchange inferred from the collinear free energies then predicts the wrong sign of the antiparallel stiffness.
The isolated-impurity and collinear-dimer spectra instead determine the leading stiffness through the two hybridized modes, reproducing its positive sign across the crossing in Fig.~\ref{fig:canting}(d).
Beyond two-dimensional nodal $d$-wave hosts relevant to cuprates and nodal infinite-layer nickelates~\cite{Harvey2025NodalNickelates}, the same scattering approach can also be applied to three-dimensional line-node superconductors, where nodal geometry modifies the intersite propagation and interaction range.

\emph{Data availability.--} The numerical data and calculation scripts are available from the author upon reasonable request.

\emph{Acknowledgments.--} The author thanks Changhee Lee, Noah~F.~Q.~Yuan, Jiaxing Zhang, Siqi Shao, Liu~Yang, and Jun-Xiao~Hui for stimulating discussions.
\nocite{NISTDLMF,Oriekhov2025Biquadratic}
\bibliography{references}

\end{document}

\title{Supplemental Material for ``Long-Range Non-Heisenberg Interaction between Resonant Magnetic Impurities in Nodal $d$-Wave Superconductors''}

\author{Yufei Zhu}
\affiliation{Wilczek Quantum Center, Shanghai Institute for Advanced Studies, Shanghai 201315, China}
\affiliation{Shanghai Branch, Hefei National Laboratory, Shanghai 201315, China}

\maketitle

\setcounter{secnumdepth}{2}
\renewcommand{\thesection}{\Alph{section}}
\renewcommand{\thesubsection}{\thesection.\arabic{subsection}}
\makeatletter
\renewcommand{\p@subsection}{}
\makeatother

\setcounter{equation}{0}
\renewcommand{\theequation}{S\arabic{equation}}
\setcounter{figure}{0}
\renewcommand{\thefigure}{S\arabic{figure}}
\renewcommand{\thetable}{S\arabic{table}}

\section{Exact two-impurity free energy}\label{secS:exactFreeEnergy}

\subsection{Spin-Nambu structure}

We obtain the interaction free energy from quasiparticle scattering between two classical moments. Consider a single-band normal state with SU(2) spin-rotation symmetry, $h_{\mathrm N}(\mathbf k)=\xi_{\mathbf k}\sigma_0$, and an even-parity spin-singlet pairing potential $\widehat\Delta(\mathbf k)=\Delta_{\mathbf k}i\sigma_y$, with $\xi_{-\mathbf k}=\xi_{\mathbf k}$ and $\Delta_{-\mathbf k}=\Delta_{\mathbf k}$. In the time-reversed-hole basis $\Psi_{\mathbf k}=(c_{\mathbf k\uparrow},c_{\mathbf k\downarrow},c^\dagger_{-\mathbf k\downarrow},-c^\dagger_{-\mathbf k\uparrow})^{\mathsf T}$, the Hamiltonian factorizes as $\mathcal H_{\mathbf k}=h_{\mathbf k}\otimes\sigma_0$, with
\begin{equation}
h_{\mathbf k}
=\begin{pmatrix}
\xi_{\mathbf k} & \Delta_{\mathbf k}\\
\Delta_{\mathbf k}^* & -\xi_{\mathbf k}
\end{pmatrix}.
\label{eqS:bdgBlock}
\end{equation}
The two spin blocks are identical, and a global gauge makes $\Delta_{\mathbf k}$ real in the time-reversal-symmetric single-component realization. The hole-basis transformation gives $(i\sigma_y)[-M(\mathbf S_i\cdot\boldsymbol\sigma)^{\mathsf T}](-i\sigma_y)=M\mathbf S_i\cdot\boldsymbol\sigma$, so a pure local exchange field has the form $V_i=M\mathbf S_i\cdot\boldsymbol\sigma\tau_0$, where $|\mathbf S_i|=1$ and the common moment magnitude is absorbed into $M>0$.

\subsection{Local response}
\label{secS:localCancellation}

Single-impurity scattering depends on the local Green's function, whose Nambu structure follows from the momentum integral
\begin{equation}
\begin{aligned}
G_{\mathbf0}(i\omega)
&=-\int_{\mathrm{BZ}}\frac{d^2k}{(2\pi)^2}
\frac{i\omega\tau_0+\xi_{\mathbf k}\tau_z+\Delta_{\mathbf k}\tau_x}
{\omega^2+E_{\mathbf k}^2}\\
&\equiv-i\gamma(\omega)\tau_0-b(\omega)\tau_z,
\end{aligned}
\label{eqS:localCancellation}
\end{equation}
where $E_{\mathbf k}^2=\xi_{\mathbf k}^2+\Delta_{\mathbf k}^2$. We consider pairing symmetries for which the local anomalous integral vanishes. For the square-lattice $d_{x^2-y^2}$ realization, exchanging $k_x$ and $k_y$ reverses $\Delta_{\mathbf k}$ while preserving $\xi_{\mathbf k}$, $E_{\mathbf k}^2$, and the integration measure. This cancels the anomalous integral at every frequency. We consider a particle-hole-asymmetric normal-state density of states with $b_0\equiv b(0)\ne0$. For $\omega>0$, both coefficients are real and $\gamma(\omega)>0$. This asymmetry concerns the normal-state band, while the BdG Hamiltonian still has particle-hole redundancy.

\subsection{Connected free energy}

The interaction free energy is obtained by removing the two isolated-impurity contributions from the free energy of the pair. At temperature $T$, the fermionic Matsubara frequencies are $\omega_n=(2n+1)\pi T$. With normalized Brillouin-zone measure $\int_{\mathrm{BZ}}d^2k/(2\pi)^2=1$, the clean Green's function is
\begin{equation}
G_{\mathbf R}(z)
=\int_{\mathrm{BZ}}\frac{d^2k}{(2\pi)^2}
e^{i\mathbf k\cdot\mathbf R}(z-h_{\mathbf k})^{-1}.
\label{eqS:generalGreen}
\end{equation}
At real energy $\varepsilon$, the retarded function is evaluated at $z=\varepsilon+i0$. The positive-branch density of states of one Nambu block is $\rho_+(\varepsilon)=\int_{\mathrm{BZ}}d^2k\,\delta(\varepsilon-E_{\mathbf k})/(2\pi)^2$. The spectral representation of the local Green's function gives
\begin{equation}
\gamma(\omega)=\omega\int_0^{E_{\max}}
\frac{\rho_+(\varepsilon)}{\omega^2+\varepsilon^2}\,d\varepsilon,
\qquad E_{\max}=\max_{\mathbf k}E_{\mathbf k}.
\label{eqS:spectralGamma}
\end{equation}
For complex frequency, write $G_{\mathbf0}(z)=-g(z)\tau_0-\tilde b(z)\tau_z$, so that $g(i\omega)=i\gamma(\omega)$ and $\tilde b(i\omega)=b(\omega)$. Summing repeated scattering at one site gives $T_i=[V_i^{-1}-G_{\mathbf0}]^{-1}$, or
\begin{equation}
T_i^{-1}(i\omega_n)
=i\gamma(\omega_n)+b(\omega_n)\tau_z+c\mathbf S_i\cdot\boldsymbol\sigma,
\qquad c=M^{-1}.
\label{eqS:generalTmatrix}
\end{equation}
The zero-frequency eigenvalues of $T_i^{-1}$ are $\pm b_0\pm c$, so the isolated resonance reaches zero energy at $c=|b_0|$.
For impurity positions $\mathbf r_1$ and $\mathbf r_2$, write $\mathbf R=\mathbf r_1-\mathbf r_2$ and $R=|\mathbf R|$. Multiplying the BdG equation by the clean Green's function gives $\Psi(\mathbf r_i)=\sum_jG_{\mathbf r_i-\mathbf r_j}(z)V_j\Psi(\mathbf r_j)$.

In Eq.~\eqref{eqS:generalGreen}, inversion symmetry makes $(i\omega-h_{\mathbf k})^{-1}$ even in $\mathbf k$, so only the cosine part of the Fourier phase contributes. In the gauge specified in Sec.~\ref{secS:exactFreeEnergy}, the intersite response is
\begin{equation}
G_{\mathbf R}(i\omega)=G_{-\mathbf R}(i\omega)
=-ia_R(\omega)\tau_0-b_R(\omega)\tau_z-f_R(\omega)\tau_x,
\label{eqS:intersiteComponents}
\end{equation}
with real coefficients given by
\begin{equation}
\left\{
\begin{aligned}
a_R(\omega)
&=\int_{\mathrm{BZ}}\frac{d^2k}{(2\pi)^2}
\frac{\omega\cos(\mathbf k\cdot\mathbf R)}
{\omega^2+\xi_{\mathbf k}^2+\Delta_{\mathbf k}^2},\\[3pt]
b_R(\omega)
&=\int_{\mathrm{BZ}}\frac{d^2k}{(2\pi)^2}
\frac{\xi_{\mathbf k}\cos(\mathbf k\cdot\mathbf R)}
{\omega^2+\xi_{\mathbf k}^2+\Delta_{\mathbf k}^2},\\[3pt]
f_R(\omega)
&=\int_{\mathrm{BZ}}\frac{d^2k}{(2\pi)^2}
\frac{\Delta_{\mathbf k}\cos(\mathbf k\cdot\mathbf R)}
{\omega^2+\xi_{\mathbf k}^2+\Delta_{\mathbf k}^2}.
\end{aligned}
\right.
\label{eqS:intersiteCoefficientIntegrals}
\end{equation}
At zero separation, these coefficients reduce to $\gamma(\omega)$, $b(\omega)$, and zero, respectively.

Define the scattering source amplitudes $\alpha_i=V_i\Psi(\mathbf r_i)$ and $\alpha=(\alpha_1,\alpha_2)^{\mathsf T}$. The two-position equation becomes $V_i^{-1}\alpha_i-\sum_jG_{\mathbf r_i-\mathbf r_j}(z)\alpha_j=0$, or $\mathcal M_\theta(z)\alpha = 0$. On the Matsubara axis,
\begin{equation}
\mathcal M_\theta(i\omega)=
\begin{pmatrix}
T_1^{-1}(i\omega)&-G_{\mathbf R}(i\omega)\\
-G_{-\mathbf R}(i\omega)&T_2^{-1}(i\omega)
\end{pmatrix}.
\label{eqS:inverseScattering}
\end{equation}
A nonzero solution requires $\det\mathcal M_\theta(z)=0$, with physical resonances obtained by retarded continuation. On a finite lattice, let $\mathcal H_0$, $\mathcal H_i$ ($i=1,2$),
and $\mathcal H_{12}$ denote the BdG Hamiltonians of the clean host,
the host with impurity $i$, and the host with both impurities,
respectively. At $z=i\omega_n$, the determinant ratio entering the
connected grand potential $\Omega_{12}-\Omega_1-\Omega_2+\Omega_0$ is
\begin{equation}
\begin{aligned}
D_\theta(z)
&=\frac{\det(z-\mathcal H_{12})\,\det(z-\mathcal H_0)}
        {\det(z-\mathcal H_1)\,\det(z-\mathcal H_2)}\\
&=\frac{\det\mathcal M_\theta(z)}
        {\det T_1^{-1}(z)\,\det T_2^{-1}(z)}
 =\det_{\mathrm{N,s}}\!
  \left[1-T_1G_{\mathbf R}T_2G_{-\mathbf R}\right].
\end{aligned}
\label{eqS:generalConnected}
\end{equation}
Because the impurity potentials are local, $\det(1-AB)=\det(1-BA)$
reduces each determinant relative to the clean host to the impurity
sites. Factoring out the impurity potentials then gives the same
factor $\det V_1\det V_2$ in the numerator and denominator, where it
cancels. Eliminating the second site block gives the last equality.
In the thermodynamic limit, the site Green's functions are given by
the Brillouin-zone integrals above. The local normal term makes $T_i$ a matrix in both Nambu and spin space, so the factors in Eq.~\eqref{eqS:generalConnected} do not commute in general. Dividing out the single-impurity contributions leaves only scattering processes that visit both impurities. The connected thermodynamic potential is
\begin{equation}
\Omega_R(\theta;T)
=-\frac{T}{2}\sum_n\ln D_\theta(i\omega_n),
\qquad
\mathbf S_1\cdot\mathbf S_2=\cos\theta.
\label{eqS:generalFreeEnergy}
\end{equation}
The two single-impurity factors are independent of spin direction, so $D_\theta/D_\pi=\det\mathcal M_\theta/\det\mathcal M_\pi$.
The factor $1/2$ removes Nambu doubling. We choose the logarithmic branch continuously from $\lim_{|\omega_n|\to\infty}\ln D_\theta=0$. Hermiticity gives $D_\theta(-i\omega_n)=D_\theta(i\omega_n)^*$, combining opposite-frequency contributions into a real free energy. Thus
\begin{equation}
\Omega_R(\theta;T)-\Omega_R(\pi;T)
=-T\sum_{n\geq0}\operatorname{Re}\ln
\frac{D_\theta(i\omega_n)}{D_\pi(i\omega_n)}.
\label{eqS:positiveFrequencyRelative}
\end{equation}

\section{Universal free-energy scaling}
\label{secS:universalScaling}
\subsection{Scales and frequency window}
\label{secS:scalingConditions}

The local and intersite Green's functions set the units needed to compare the free energy at different separations. We use the relative-angle free energy $\Omega_R(\theta;T)-\Omega_R(\pi;T)$ derived in Sec.~\ref{secS:exactFreeEnergy} and keep the host unchanged. We choose separation sequences for which the leading contributions from the nodes do not cancel.

At zero frequency, $G_{\mathbf R}(0)=G_{-\mathbf R}(0)$ is Hermitian and traceless. The intersite amplitude $q_R>0$ and the energy $w_R$ are defined by
\begin{equation}
G_{\mathbf R}(0)G_{-\mathbf R}(0)=q_R^2\tau_0,\qquad q_R^2=b_R(0)^2+f_R(0)^2,
\qquad \gamma(w_R)=q_R.
\label{eqS:physicalScale}
\end{equation}
Here $G_{\mathbf R}(0)=\lim_{\omega\to0^+}G_{\mathbf R}(i\omega)$, and $w_R$ lies on the increasing low-frequency branch of $\gamma$. As the separation grows, $q_R$ and $w_R$ tend to zero. We hold $x=(c-|b_0|)/q_R$, $\zeta=T/w_R>0$, and $\theta$ fixed by tuning $c=|b_0|+xq_R$ and $T=\zeta w_R$. The detuning $x$ can have either sign. The host and separation determine $\eta_R=b_R(0)^2/q_R^2\in[0,1]$, the relative weight of normal propagation. With $u=\omega/w_R$, the Matsubara frequencies satisfy $\omega_n=w_Ru_n$, where $u_n=(2n+1)\pi\zeta$. The physical frequencies decrease with $w_R$, while their values in units of $w_R$ remain fixed.

Choose a large fixed $U>\pi\zeta$. The exact free energy separates into
\begin{equation}
\Omega_R(\theta;T)-\Omega_R(\pi;T)=
\underbrace{-T\sum_{\omega_n\leq Uw_R}\operatorname{Re}\ln
\frac{D_\theta(i\omega_n)}{D_\pi(i\omega_n)}}_{L_R(U)}
+
\underbrace{-T\sum_{\omega_n>Uw_R}\operatorname{Re}\ln
\frac{D_\theta(i\omega_n)}{D_\pi(i\omega_n)}}_{H_R(U)}.
\label{eqS:splitSum}
\end{equation}
Here $L_R(U)$ contains the low-frequency terms with $\omega_n\leq Uw_R$, and $H_R(U)$ contains the remaining terms. Both sums run over $n\geq0$.

\subsection{Low-frequency contribution}
\label{secS:lowFrequencyContribution}

The first sum in Eq.~\eqref{eqS:splitSum} contains finitely many terms at fixed $U$ and $\zeta$. We evaluate their limits using the local and intersite responses. The estimates in Secs.~\ref{secS:nodalRealizations} and \ref{secS:technicalEstimates} establish the uniform relations
\begin{equation}
\begin{aligned}
\frac{\gamma(w_Ru)}{q_R}&=u+o(1),\qquad
\frac{b(w_Ru)-b_0}{q_R}=o(1),\\
\frac{\|G_{\mathbf R}(iw_Ru)-G_{\mathbf R}(0)\|}{q_R}&=o(1),\qquad 0\leq u\leq U.
\end{aligned}
\label{eqS:compactResponse}
\end{equation}
In the leading resonance block, $i\gamma(\omega)$ supplies the frequency dependence $iq_Ru$, while $b(\omega)$ and $G_{\mathbf R}(i\omega)$ reduce to their static values.

Rotate the spin basis separately at the two sites. The projector $P_i=[1-\operatorname{sgn}(b_0)\tau_z\mathbf S_i\cdot\boldsymbol\sigma]/2$ selects the two local Nambu-spin components whose inverse-scattering eigenvalues vanish at $c=|b_0|$. With $P=P_1\oplus P_2$ and $Q=1-P$, both projectors have rank four. On bounded $x$ intervals, the singular values of $Q\mathcal M_\theta Q$ remain bounded below by a positive multiple of $|b_0|$. Eliminating $Q\alpha$ gives $S_\theta P\alpha=0$, where the resulting Schur complement is
\begin{equation}
S_\theta=P\mathcal M_\theta P-
P\mathcal M_\theta Q(Q\mathcal M_\theta Q)^{-1}Q\mathcal M_\theta P.
\label{eqS:schurComplement}
\end{equation}
The second term is $O(q_R^2/|b_0|)$ on the fixed frequency window, and the ratio of the two nonresonant $Q$ determinants tends to one.

The four rows and columns of the resonant block label the two resonant amplitudes at the first site followed by the two at the second site. In a real phase convention, $S_\theta(iw_Ru)/q_R=iuI_4-H_\theta/w_R+o(1)$. Multiplying by $w_R$ gives $(w_R/q_R)S_\theta(i\omega)=i\omega I_4-H_\theta+o(w_R)$ at $\omega=w_Ru$, so $H_\theta$ has energy units. The local detunings give the diagonal entries $\pm x$. Normal propagation preserves the Nambu eigenvalue and connects equal local spin projections, whose overlap is $\cos(\theta/2)$. Anomalous propagation reverses the Nambu eigenvalue and connects opposite projections, whose overlap has magnitude $\sin(\theta/2)$. The leading Hermitian resonance Hamiltonian is
\begin{subequations}
\begin{equation}
\frac{H_\theta}{w_R}=
\begin{pmatrix}
x&0&-\frac{b_R(0)}{q_R}\cos\frac\theta2&-\frac{f_R(0)}{q_R}\sin\frac\theta2\\
0&-x&\frac{f_R(0)}{q_R}\sin\frac\theta2&\frac{b_R(0)}{q_R}\cos\frac\theta2\\
-\frac{b_R(0)}{q_R}\cos\frac\theta2&\frac{f_R(0)}{q_R}\sin\frac\theta2&x&0\\
-\frac{f_R(0)}{q_R}\sin\frac\theta2&\frac{b_R(0)}{q_R}\cos\frac\theta2&0&-x
\end{pmatrix}.
\label{eqS:effectiveHamiltonian}
\end{equation}
Relabeling the two local resonant basis vectors can reverse $x$ or coupling signs without changing the spectrum.
For $p=\pm1$, vectors of the form $(v_1,v_2,pv_1,-pv_2)^{\mathsf T}$ span an invariant subspace. In the coordinates $(v_1,v_2)$ the reduced block is
\begin{equation}
\frac{H_{\theta,p}}{w_R}
=-p\frac{b_R(0)}{q_R}\cos\frac\theta2\,I_2
+\begin{pmatrix}
x & p\frac{f_R(0)}{q_R}\sin\frac\theta2\\
p\frac{f_R(0)}{q_R}\sin\frac\theta2 & -x
\end{pmatrix}.
\label{eqS:effectiveBlock}
\end{equation}
\end{subequations}
The normal amplitude shifts the center of each block, while the anomalous amplitude mixes the levels at $+x$ and $-x$.

For a propagation weight $\eta$, define
\begin{equation}
m_0=\sqrt{x^2+1-\eta},\qquad
m_\pm=\left|\sqrt{x^2+(1-\eta)\sin^2(\theta/2)}
\pm\sqrt\eta\cos(\theta/2)\right|.
\label{eqS:scaledResonances}
\end{equation}
The spectrum of $H_\theta$ is $\{\pm w_Rm_+,\pm w_Rm_-\}$, counted with multiplicity. The two quasiparticle modes have energy $w_Rm_0$ at antiparallel alignment. Therefore
\begin{equation}
\frac{D_\theta(iw_Ru)}{D_\pi(iw_Ru)}
=\frac{(u^2+m_+^2)(u^2+m_-^2)}{(u^2+m_0^2)^2}+o(1),
\label{eqS:physicalDeterminantLimit}
\end{equation}
where $\eta=\eta_R$ in each finite-$R$ comparison. Convergence is uniform for bounded $x$, all angles, and $u$ in compact positive intervals along the chosen noncanceling sequence. For $u>0$, the leading ratio is positive and therefore has a finite logarithm. At fixed $U$ and $\zeta>0$, this gives the finite-sum connection
\begin{equation}
\frac{L_R(U)}{w_R}
+\zeta\sum_{u_n\leq U}
\ln\frac{(u_n^2+m_+^2)(u_n^2+m_-^2)}{(u_n^2+m_0^2)^2}
=o(1),\qquad \eta=\eta_R.
\label{eqS:truncatedScalingSum}
\end{equation}

\subsection{Complete free energy}
\label{secS:finiteTemperatureScaling}

The full Green's functions satisfy the tail bound proved in Sec.~\ref{secS:frequencyIntegral}
\begin{equation}
\limsup_{R\to\infty}\frac{|H_R(U)|}{w_R}
\leq\limsup_{R\to\infty}\frac{T}{w_R}\sum_{\omega_n>Uw_R}
\left|\operatorname{Re}\ln\frac{D_\theta(i\omega_n)}{D_\pi(i\omega_n)}\right|
\leq\frac{C_1}{U}.
\label{eqS:freeEnergyTail}
\end{equation}
The bound is uniform in $\theta$, bounded $x$, and bounded $T/w_R$, including sequences approaching zero.

\begin{figure}[!ht]
\centering
\includegraphics[width=3.4in]{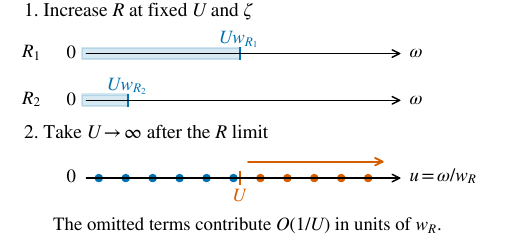}
\caption{Two successive limits recover the full Matsubara free energy. For the two separations shown, $w_{R_2}<w_{R_1}$, so the same Matsubara indices correspond to a narrower physical frequency window at $R_2$. The orange points show additional terms on the unchanged grid of spacing $2\pi\zeta$ as $U$ increases.}
\label{figS:frequencyWindow}
\end{figure}

The limiting logarithmic series also has a tail bounded by $C_2/U$, as shown in Sec.~\ref{secS:frequencyIntegral}. The finite-window error in Eq.~\eqref{eqS:truncatedScalingSum}, the microscopic tail, and this series tail together give
\begin{equation}
\limsup_{R\to\infty}\left|
\frac{\Omega_R(\theta;T)-\Omega_R(\pi;T)}{w_R}
+\zeta\sum_{n=0}^{\infty}
\ln\frac{(u_n^2+m_+^2)(u_n^2+m_-^2)}{(u_n^2+m_0^2)^2}
\right|\leq\frac{C_1+C_2}{U},\qquad \eta=\eta_R.
\label{eqS:combinedLimitBound}
\end{equation}
The infinite series therefore gives the leading term of the complete free energy when $U\to\infty$ after $R\to\infty$. Figure~\ref{figS:frequencyWindow} illustrates the two successive limits.

For $a,b\geq0$ and $\zeta>0$, the fermionic sum is
\begin{equation}
\sum_{n=0}^{\infty}\ln
\frac{(2n+1)^2\pi^2\zeta^2+a^2}
{(2n+1)^2\pi^2\zeta^2+b^2}
=\ln\frac{\cosh[a/(2\zeta)]}{\cosh[b/(2\zeta)]}.
\label{eqS:fermionicLogSum}
\end{equation}
This identity follows from the infinite product for $\cosh$ in Eq.~(4.36.2) of Ref.~\cite{NISTDLMF}. Hence
\begin{equation}
\begin{aligned}
\Phi_\theta(x;\zeta,\eta)
&=\zeta\ln
\frac{\cosh^2[m_0/(2\zeta)]}
{\cosh[m_+/(2\zeta)]\cosh[m_-/(2\zeta)]},\\
\Omega_R(\theta;T)-\Omega_R(\pi;T)
&=w_R\Phi_\theta(x;\zeta,\eta_R)+o(w_R).
\end{aligned}
\label{eqS:thermalScalingFunction}
\end{equation}
The convergence is uniform for bounded $x$ and for $\zeta$ in closed positive intervals. A limit of $\eta_R$ is not required for comparison with the function at each separation's actual propagation weight.

At resonance and fixed $\zeta=0.2$, rotating one moment from antiparallel alignment to a right angle costs about a quarter of $w_R$ for the axial pairs considered here, where anomalous propagation dominates. In the square-lattice model, we fix $t'=-0.2t$ and $\Delta_0=0.4t$ and choose the chemical potential so that a node lies at $(9\pi/20,9\pi/20)$. The axial separations $R/a=81,161,321$ then have the same nodal phases. In the full lattice calculation, the rotation cost in units of $w_R$ increases from $0.259$ at $R=81a$ to $0.264$ at $R=321a$, approaching the value $0.281$ predicted by Eq.~\eqref{eqS:thermalScalingFunction} at the corresponding propagation weights $\eta_R$.

The $\zeta\to0^+$ limit of Eq.~\eqref{eqS:thermalScalingFunction} gives the general-angle zero-temperature expression and its collinear form, Eq.~(7) of the main text, and Sec.~\ref{secS:frequencyIntegral} obtains the same endpoint from the microscopic integral at $T=0$ and from Matsubara sums with $T/w_R\to0$, including zero-energy crossings. At $x=0$, $\Phi_0$ has the sign of $1/2-\eta$ for every finite $\zeta\geq0$.

\section{Nodal Green's functions and resonance spectrum}
\label{secS:nodalSpectrum}
\label{secS:nodalRealizations}

The nodal Green's functions determine the scales in the universal free energy and the spectrum of the impurity resonances. The lattice hosts have finite-range hopping and pairing and are translation invariant. The spin, inversion, and impurity assumptions are those of Sec.~\ref{secS:exactFreeEnergy}. We measure $R$ in microscopic length units.

\subsection{Two-dimensional point nodes}
\label{secS:diracClass}

For two-dimensional point nodes, the local response and the intersite propagation determine $w_R$. Let the only impurity-coupled zero-energy excitations be finitely many isolated nondegenerate nodes $\mathbf K_\nu$. Near each node, let $V_\nu$ be a nonsingular velocity matrix and let the Hermitian matrices $\Gamma_{\nu1,2}$ square to $\tau_0$ and anticommute. Then
\begin{equation}
h_{\mathbf K_\nu+\mathbf p}
=(V_\nu\mathbf p)_1\Gamma_{\nu1}
+(V_\nu\mathbf p)_2\Gamma_{\nu2}
+O(|\mathbf p|^2).
\label{eqS:generalDiracHamiltonian}
\end{equation} For one $2\times2$ Nambu block, the positive-branch density of states is $A\varepsilon+O(\varepsilon^3)$, where $A=\sum_\nu\frac{1}{2\pi|\det V_\nu|}$.
Equation~\eqref{eqS:spectralGamma} therefore gives
\begin{equation}
\gamma(\omega)
=A\omega\ln\left(\frac{\Lambda}{\omega}\right)+O(\omega^3\ln(\Lambda/\omega)),
\label{eqS:generalDiracLocal}
\end{equation}
with the term linear in $\omega$ absorbed into the effective scale $\Lambda$.

For the linearized dispersion at node $\nu$, the quasiparticle transit time between the impurities is $\rho_\nu=|\boldsymbol\rho_\nu|$, where $\boldsymbol\rho_\nu=V_\nu^{-T}\mathbf R$. With $\boldsymbol\Gamma_\nu=(\Gamma_{\nu1},\Gamma_{\nu2})$, the two-dimensional Fourier transforms~\cite{NISTDLMF} give
\begin{equation}
G_{\nu,\mathbf R}^{\mathrm D}(i\omega)
=-\frac{i e^{i\mathbf K_\nu\cdot\mathbf R}}
{2\pi|\det V_\nu|}
\left[
\omega K_0(|\omega|\rho_\nu)\tau_0
+|\omega|K_1(|\omega|\rho_\nu)
\widehat{\boldsymbol\rho}_\nu\cdot\boldsymbol\Gamma_\nu
\right],
\label{eqS:generalDiracKernel}
\end{equation}
where $\widehat{\boldsymbol\rho}_\nu=\boldsymbol\rho_\nu/\rho_\nu$ and $K_j$ is the modified Bessel function of the second kind. Summing over the nodes gives $G_{\mathbf R}^{\mathrm D}(i\omega)=\sum_\nu G_{\nu,\mathbf R}^{\mathrm D}(i\omega)$.
Along separations for which the direction and nodal phase factors converge and the leading nodal matrix sum $\mathcal B_*=\lim_{R\to\infty}R\sum_\nu G_{\nu,\mathbf R}^{\mathrm D}(0)$ is nonzero,
\begin{equation}
q_R=\frac{\kappa_2}{R}+o(R^{-1}),
\qquad
\kappa_2^2=\frac12\operatorname{tr}_{\mathrm N}(\mathcal B_*^2)>0.
\label{eqS:generalDiracq}
\end{equation}
The uniform band-curvature error in Eq.~\eqref{eqS:generalDiracRemainder} is $O(R^{-2})$. Together with the small-argument Bessel limits, it gives the uniform intersite estimate in Eq.~\eqref{eqS:generalDiracCompact} used in Sec.~\ref{secS:lowFrequencyContribution}.

Inverting the local response gives
\[
w_R=\frac{\kappa_2}{AR\ln R}[1+o(1)].
\]

For the tight-binding model in Fig.~2 of the main text, the four nodes remain at $(\pm\pi/2,\pm\pi/2)$. At $\mu=0$ the nodal velocities are $v_F=2\sqrt2t$ and $v_\Delta=\Delta_0/\sqrt2$, so $v_F/v_\Delta=10$ for $\Delta_0=0.4t$. Writing $R_\pm=R_x\pm R_y$, the static four-node sum in Eq.~\eqref{eqS:generalDiracKernel} gives
\[
\begin{aligned}
b_R^{\mathrm D}(0)&=-\frac{2}{\pi\Delta_0}\left[
\frac{R_+\sin(\pi R_+/2)}{R_+^2+(v_F/v_\Delta)^2R_-^2}
+\frac{R_-\sin(\pi R_-/2)}{R_-^2+(v_F/v_\Delta)^2R_+^2}\right],\\
f_R^{\mathrm D}(0)&=\frac{2v_F}{\pi\Delta_0v_\Delta}\left[
\frac{R_-\sin(\pi R_+/2)}{R_+^2+(v_F/v_\Delta)^2R_-^2}
+\frac{R_+\sin(\pi R_-/2)}{R_-^2+(v_F/v_\Delta)^2R_+^2}\right].
\end{aligned}
\]
This sum gives $|b_R^{\mathrm D}/f_R^{\mathrm D}|=0.1$ and $\eta_R^{\mathrm D}\simeq0.0099$ for $(161,0)$, compared with approximately $7.62$ and $0.983$ for $(161,160)$. Anisotropic propagation and interference among nodes therefore explain the opposite normal and anomalous weights of the two pairs. For even $R_x+R_y$, both sine factors vanish and the leading $1/R$ contribution cancels. The near-diagonal separation $(161,160)$ avoids this cancellation.

For Fig.~2 of the main text, $|b_0|/q_R=0$ corresponds to $t'=0$. Matching $|b_0|/q_R=1$ and $40$ gives $t'/t\simeq-0.00124,-0.0538$ for $\mathbf R/a=(161,0)$ and $t'/t\simeq-0.00314,-0.241$ for $\mathbf R/a=(161,160)$.

\subsection{Resonance Hamiltonians and spectra}
\label{secS:localResponse}\label{secS:effectiveSpectrum}

In Eq.~\eqref{eqS:inverseScattering}, the diagonal block at site $i$ is $g(z)+\tilde b(z)\tau_z+c\mathbf S_i\cdot\boldsymbol\sigma$, with zero-frequency eigenvalues $\pm b_0\pm c$. On the two amplitudes satisfying $\tau_z(\mathbf S_i\cdot\boldsymbol\sigma)=-\operatorname{sgn}(b_0)$, the zero-frequency block at $c=|b_0|+xq_R$ reduces to $xq_R\mathbf S_i\cdot\boldsymbol\sigma$ and has eigenvalues $\pm xq_R$.

For collinear moments, spin conservation splits Eq.~\eqref{eqS:effectiveHamiltonian} into two blocks.
For parallel moments, normal propagation couples states with the same detuning.
For antiparallel moments, anomalous propagation couples states with opposite detunings.
We choose the block with first diagonal entry $|x|w_R$ and fix the relative phase to make the coupling nonnegative.
Writing $E=|x|w_R+o(w_R)$ for the isolated resonance energy derived below gives Eq.~(8) of the main text,
\begin{equation}
H_{\uparrow\uparrow}=
\begin{pmatrix}E&w_R\sqrt{\eta_R}\\w_R\sqrt{\eta_R}&E\end{pmatrix},
\qquad
H_{\uparrow\downarrow}=
\begin{pmatrix}E&w_R\sqrt{1-\eta_R}\\w_R\sqrt{1-\eta_R}&-E\end{pmatrix}.
\label{eqS:collinearBlocks}
\end{equation}
Diagonalizing these blocks and including their particle-hole partners gives two nonnegative mode energies $e$ per configuration,
\begin{equation}
\begin{aligned}
e&=E+w_R\sqrt{\eta_R}\quad\text{or}\quad e=|E-w_R\sqrt{\eta_R}|,\qquad \theta=0,\\
e&=\sqrt{E^2+w_R^2(1-\eta_R)}\quad\text{for both modes},\qquad \theta=\pi.
\end{aligned}
\label{eqS:levels}
\end{equation}
For branches whose scaled energy stays bounded away from zero, Sec.~\ref{secS:fourierEstimates} shows that the real parts of the two-site scattering poles agree with these energies to $o(w_R)$, and their half-widths are $o(w_R)$. A vanishing scaled energy marks a crossing of the leading spectrum.

The isolated resonance can decay into the nodal continuum. For $x\ne0$, the local eigenvalue $-|x|q_R$ gives a positive-energy pole $z_b=E-i\Gamma_b$ on the continuation through the positive-energy cut. For $E>0$, the scalar local response is $g^{\mathrm R}(E)=AE[\ln(\Lambda/E)+i\pi/2]+o(E)$. Equation~\eqref{eqS:secondSheet} gives the continuation of $g$ through the positive-energy cut, and the pole equation for the selected local eigenvalue reads $g^{\mathrm{II}}(z_b)=|x|q_R+O[z_b^2\operatorname{Log}(\Lambda/z_b)]$. The imaginary part of the pole equation gives
\begin{equation}
\frac{\Gamma_b}{E}
=\frac{\pi}{2[\ln(\Lambda/E)-1]}[1+o(1)].
\label{eqS:linewidth}
\end{equation}
The real part gives $|x|q_R=AE\ln(\Lambda/E)[1+o(1)]$. Comparing with $q_R=\gamma(w_R)=Aw_R\ln(\Lambda/w_R)[1+o(1)]$ yields $E=|x|w_R+o(w_R)$ and $\Gamma_b=o(w_R)$ at fixed $0<|x|<\infty$. At $x=0$ we use $E=0$ for the isolated threshold, where the singular part of $T_i$ is proportional to $[z\operatorname{Log}(\Lambda/z)]^{-1}$.

At $\theta=0$ and $\pi$, the mode energies $w_Rm_\pm$ from Eq.~\eqref{eqS:scaledResonances} reproduce the respective collinear spectra in Eq.~\eqref{eqS:levels} to leading order, with $m_+=m_-=m_0$ for antiparallel moments. A positive-energy quasiparticle mode $e$ has empty and occupied states with energies $-e/2$ and $e/2$, giving $Z_e=2\cosh[e/(2T)]$. The free energy of this mode is $-T\ln Z_e$. Summing over all signed BdG levels counts each mode twice. The isolated-impurity terms are common to the two configurations and cancel in their difference. Omitting these common terms, the multiplicities give
\begin{equation}
\begin{aligned}
\Omega_{\uparrow\uparrow}^{\mathrm{lim}}&=-T\ln[2\cosh(w_Rm_+/(2T))]-T\ln[2\cosh(w_Rm_-/(2T))],\\
\Omega_{\uparrow\downarrow}^{\mathrm{lim}}&=-2T\ln[2\cosh(w_Rm_0/(2T))],\\
\Omega_{\uparrow\uparrow}^{\mathrm{lim}}-\Omega_{\uparrow\downarrow}^{\mathrm{lim}}
&=w_R\Phi_0(x;\zeta,\eta_R),
\end{aligned}
\label{eqS:limitingSpectralCounting}
\end{equation}
where $m_\pm$ on the first line are evaluated at $\theta=0$. This reproduces the $\theta=0$ case of Eq.~\eqref{eqS:thermalScalingFunction}.

\subsection{Four-mode crossover}
\label{secS:symmetricConnection}

At $c=|b_0|+xq_R$, the local eigenvalues $\pm b_0\pm c$ are $\{\pm xq_R,\,\pm(2|b_0|+xq_R)\}$. When $|b_0|$ and $q_R$ are comparable, intersite propagation couples both pairs. The eigenvalues of $-(w_R/q_R)\mathcal M_\theta(0)$ are $\pm\varepsilon_{\theta j}$, with four nonnegative mode energies counted by continuity at zero. At $\omega=w_Ru$ the leading matrix is $\mathcal M_\theta(0)+iq_RuI_8$. Its determinant relative to antiparallel alignment is $\prod_{j=1}^4[(u^2+\varepsilon_{\theta j}^2/w_R^2)/(u^2+\varepsilon_{\pi j}^2/w_R^2)]$. Equation~\eqref{eqS:fermionicLogSum} gives Eq.~(9) of the main text. At zero temperature the leading dimensional free-energy difference is $\frac12\sum_{j=1}^4(\varepsilon_{\pi j}-\varepsilon_{\theta j})$. Section~\ref{secS:frequencyIntegral} controls the difference from the complete lattice free energy.

For parallel moments, even and odd site combinations separate the two Nambu matrices with normal entries $b_0\pm b_R(0)$ and anomalous entries $\pm f_R(0)$. For antiparallel moments, the square of $\mathcal M_\pi(0)$ in either spin sector has a scalar part $b_0^2+c^2+q_R^2$. The remaining two terms anticommute and have magnitudes $2|b_0|c$ and $2|b_0 b_R(0)|$. The collinear energies are
\begin{equation}
\begin{aligned}
\varepsilon_{0j}
&=\frac{w_R}{q_R}\left|c\pm\sqrt{[b_0\pm b_R(0)]^2+f_R(0)^2}\right|,\\
\varepsilon_{\pi,\pm}
&=\frac{w_R}{q_R}\sqrt{\left[\sqrt{c^2+b_R(0)^2}\pm|b_0|\right]^2+f_R(0)^2}.
\end{aligned}
\label{eqS:fourModeCollinear}
\end{equation}
The two signs in the first line are independent. Each energy in the second line is doubly degenerate.

For antiparallel moments, a given quasiparticle spin has opposite local projections. Normal propagation preserves spin and the eigenvalue of $\tau_z$, so it connects the resonant pair on one site to the second pair on the other. For the near-diagonal pair at $|b_0|/q_R=1$, $x=0.75$, and $\zeta=0.2$, normal propagation in the antiparallel configuration mixes the uncoupled levels at $+2.75w_R$ and $-0.75w_R$ on opposite sites. The parallel-minus-antiparallel free energy is $0.239w_R$ from Eq.~(9) of the main text using the energies in Eq.~\eqref{eqS:fourModeCollinear} and $0.241w_R$ in the full lattice calculation. Setting $f_R(0)=0$ in the effective matrix while keeping the normal amplitude and energy units fixed still gives a positive difference. Rotating one moment from antiparallel alignment to a right angle costs $0.167w_R$ in the lattice calculation and $0.170w_R$ in the four-mode result.

A vanishing $b_0$ alone specifies only a zero-frequency cancellation. In the square lattice at $\mu=t'=0$, translation by $(\pi,\pi)$ reverses both $\xi_{\mathbf k}$ and $\Delta_{\mathbf k}$. The denominator in Eq.~\eqref{eqS:localCancellation} is invariant, so the particle-hole symmetry gives $b(\omega)\equiv0$.

At this symmetric endpoint, take $c/q_R$ fixed. A common Nambu rotation at the two sites in Eq.~\eqref{eqS:inverseScattering} diagonalizes $b_R(0)\tau_z+f_R(0)\tau_x$, with eigenvalues $\pm q_R$. In either sector the frequency-independent part of the leading inverse scattering matrix has diagonal entries $c\mathbf S_i\cdot\boldsymbol\sigma$ and intersite entry $\pm q_R$. Squaring this frequency-independent matrix gives diagonal entries $c^2+q_R^2$ and intersite entry $\pm c q_R(\mathbf S_1+\mathbf S_2)\cdot\boldsymbol\sigma$. Since $|\mathbf S_1+\mathbf S_2|=2\cos(\theta/2)$, the quasiparticle energies are $w_R\sqrt{1+(c/q_R)^2\pm2(c/q_R)\cos(\theta/2)}$, with one copy from each Nambu sector. For $\theta=\pi$ all four equal $w_R\sqrt{1+(c/q_R)^2}$. Equation~\eqref{eqS:fermionicLogSum} gives the contribution of these modes to the angular free energy relative to antiparallel alignment, in units of $w_R$, as
\begin{equation}
2\zeta\ln
\frac{\cosh^2\!\left[\sqrt{1+(c/q_R)^2}/(2\zeta)\right]}
{\displaystyle\prod_{\pm}\cosh\!\left[\sqrt{1+(c/q_R)^2\pm2(c/q_R)\cos(\theta/2)}/(2\zeta)\right]}
.
\label{eqS:symmetricFreeEnergy}
\end{equation}
The prefactor $2\zeta$ counts the duplicated modes. At $T=0$, the collinear difference in the same units is $2\{\sqrt{1+(c/q_R)^2}\allowbreak-\max(c/q_R,1)\}$. The two squared dimensionless energies in the denominator of Eq.~\eqref{eqS:symmetricFreeEnergy} average to the antiparallel value $1+(c/q_R)^2$. Because $g_\zeta(s)=2\zeta\ln\cosh[\sqrt{s}/(2\zeta)]$ is strictly concave for $s\ge0$ and $\zeta>0$ (with strictly concave zero-temperature limit $g_0(s)=\sqrt{s}$), Eq.~\eqref{eqS:symmetricFreeEnergy} is strictly positive for all $\theta\in[0,\pi)$ whenever $c/q_R>0$, so antiparallel alignment uniquely minimizes the leading free energy while all angles are degenerate at $c=0$. At fixed $c/q_R$, the term $b_0\tau_z/q_R$ vanishes as $|b_0|/q_R\to0$, giving the same endpoint in the low-energy resonance equations.

For fixed $x$ and $|b_0|\gg q_R$, the local pair $\pm(2|b_0|+xq_R)$ has magnitude $2|b_0|+O(q_R)$ and couples to the resonant pair through intersite matrix elements of order $q_R$. Eliminating it gives the $O(q_R^2/|b_0|)$ correction in Eq.~\eqref{eqS:schurComplement}, of relative order $q_R/|b_0|$ on the inverse-scattering scale $q_R$. In the effective spectrum the two higher positive energies have a common leading sum. The first-order intersite splitting has zero trace in this pair, so its contribution to the angular free-energy difference is $O(w_R q_R/|b_0|)$ at bounded $T/w_R$. The two low energies then give Eq.~\eqref{eqS:thermalScalingFunction}.

The two-mode scaling function also applies to identical local scalar potentials when a single resonance pair is selected. Take $V_i=M\mathbf S_i\cdot\boldsymbol\sigma+U_{\mathrm{imp}}\tau_z$. In the two-dimensional subspace with $\tau_z(\mathbf S_i\cdot\boldsymbol\sigma)=\kappa=\pm1$,
\[
V_{i\kappa}=(U_{\mathrm{imp}}+\kappa M)\tau_z,
\qquad
T_{i\kappa}^{-1}=i\gamma+\left[b+\frac{1}{U_{\mathrm{imp}}+\kappa M}\right]\tau_z.
\]
A channel with $U_{\mathrm{imp}}+\kappa M=0$ has $T_{i\kappa}=0$ and is omitted from the inverse scattering matrix.
The resonance condition is $1+b_0(U_{\mathrm{imp}}+\kappa M)=0$. Define the detuning from this condition by
\[
x_U=\frac{\kappa}{q_R}\left[b_0+\frac{1}{U_{\mathrm{imp}}+\kappa M}\right].
\]
Since $\tau_z=\kappa\mathbf S_i\cdot\boldsymbol\sigma$ in this subspace, the zero-frequency inverse scattering matrix is $x_Uq_R\mathbf S_i\cdot\boldsymbol\sigma$. If the other channel is omitted or its local inverse-scattering eigenvalues have magnitudes much larger than $q_R$, reducing to the resonant subspace gives the same leading Schur complement as in Sec.~\ref{secS:lowFrequencyContribution}, up to basis signs. The intersite amplitude $q_R$, hybridization energy $w_R$, and normal-propagation weight $\eta_R$ are unchanged, and the angular free energy is $w_R\Phi_\theta(x_U;T/w_R,\eta_R)+o(w_R)$. For $U_{\mathrm{imp}}=0$ and $\kappa=-\operatorname{sgn}b_0$, the detuning reduces to the original $x$.

\subsection{Angular stiffness}
\label{secS:angularStiffness}

The same microscopic determinant fixes the angular curvature about antiparallel alignment. Set $\delta=\pi-\theta$ and define the magnetic angular stiffness by $\mathcal K_R(T)=\left.\partial_\theta^2\Omega_R(\theta;T)\right|_{\theta=\pi}$, so for $T>0$, $\Omega_R(\pi-\delta;T)-\Omega_R(\pi;T)=\mathcal K_R(T)\delta^2/2+O(\delta^4)$. The exact expression for $\mathcal K_R(T)$ is
\begin{equation}
\mathcal K_R(T)=-T\sum_{n\geq0}\operatorname{Re}
\left.\partial_\theta^2\ln D_\theta(i\omega_n)\right|_{\theta=\pi}.
\label{eqS:cantingSum}
\end{equation}
The bounds in Sec.~\ref{secS:angularConsequences} justify taking the scaling limit of the derivative kernel. On a bounded frequency window the limiting kernel is the second angle derivative of the logarithm of the two-mode determinant ratio in Eq.~\eqref{eqS:physicalDeterminantLimit}. Consequently $\mathcal K_R(T)/w_R=\left.\partial_\theta^2\Phi_\theta(x;\zeta,\eta_R)\right|_{\theta=\pi}+o(1)$, with $x$, $\zeta$, and $\eta_R$ held fixed under the angular derivative. Differentiating Eq.~\eqref{eqS:thermalScalingFunction} then gives
\begin{equation}
\frac{\mathcal K_R(T)}{w_R}
=\frac{1-\eta_R}{4m_0}\tanh\frac{m_0}{2\zeta}
-\frac{\eta_R}{8\zeta}\operatorname{sech}^2\frac{m_0}{2\zeta}+o(1),
\qquad m_0=\sqrt{x^2+1-\eta_R}.
\label{eqS:cantingScaling}
\end{equation}
For positive $\zeta$, the first term is extended continuously to $m_0=0$, with $\tanh[m_0/(2\zeta)]/m_0\to1/(2\zeta)$. At $T=0$ or as $\zeta\to0$, the microscopic curvature estimate holds uniformly provided $m_0$ stays bounded away from zero. At $x=0$, $\eta=1$, and $T=0$, the leading angular free energy has a cusp and does not admit a finite quadratic stiffness.

For branches whose scaled energies stay bounded away from zero, let $\varepsilon_{\uparrow\downarrow}$ and $\varepsilon_{\uparrow\uparrow,+}$ denote the antiparallel and upper parallel dimer pole energies (real parts). The dimer spectrum in Eq.~\eqref{eqS:levels} gives $\varepsilon_{\uparrow\downarrow}^2-E^2=(1-\eta_R)w_R^2+o(w_R^2)$ and $(\varepsilon_{\uparrow\uparrow,+}-E)^2=\eta_Rw_R^2+o(w_R^2)$. Eliminating these amplitudes gives
\begin{equation}
\begin{aligned}
\mathcal K_R(T)
={}&\frac{\varepsilon_{\uparrow\downarrow}^2-E^2}{4\varepsilon_{\uparrow\downarrow}}
\tanh\frac{\varepsilon_{\uparrow\downarrow}}{2T}\\
&-\frac{(\varepsilon_{\uparrow\uparrow,+}-E)^2}{8T}
\operatorname{sech}^2\frac{\varepsilon_{\uparrow\downarrow}}{2T}+o(w_R).
\end{aligned}
\label{eqS:spectralStiffness}
\end{equation}
At zero temperature with $m_0>0$, the normal-propagation term vanishes. For $\eta<1$, Eq.~\eqref{eqS:maximum} gives the detuning $|x_*|=\sqrt\eta$ that maximizes the zero-temperature collinear free-energy difference. At this detuning, $\mathcal K_R(0)/\varepsilon_{\uparrow\downarrow}=(1-\eta)/4+o(1)$.

For equal moments with calibrated Zeeman moment $\mu_s$, consider symmetric canting in a weak field $B_{\mathrm{ext}}$ transverse to the antiparallel axis. The Zeeman energy is $-2\mu_sB_{\mathrm{ext}}\sin(\delta/2)$. Including the independently calibrated background curvature $\mathcal K_0$, the total free energy relevant to linear response is
\[
\Omega_R(\pi-\delta;T)+\frac{\mathcal K_0}{2}\delta^2
-2\mu_sB_{\mathrm{ext}}\sin\frac\delta2.
\]
For controlled moment directions and positive total curvature along this canting mode, minimizing this energy gives $(\mathcal K_R+\mathcal K_0)\delta=\mu_sB_{\mathrm{ext}}$ to leading order, hence
\begin{equation}
\mathcal K_R(T)=\frac{\mu_s}{(d\delta/dB_{\mathrm{ext}})_0}-\mathcal K_0.
\label{eqS:calibratedCanting}
\end{equation}
For this canting mode, the calibrated moment $\mu_s$ includes any appreciable electronic contribution to the linear field torque, and $\mathcal K_0$ contains the independently calibrated anisotropy and direct exchange. The normal-propagation term can make $\mathcal K_R$ negative at finite temperature, while the canting measurement requires $\mathcal K_R+\mathcal K_0>0$. The response assumes prescribed classical moment directions and a field weak enough to leave the host spectrum and local exchange coupling effectively unchanged.

\paragraph{Lattice test of the spectroscopic stiffness.}
For the detuned pair in Fig.~3(c),(d) of the main text, we fix $t'=-0.2t$, $\mu=0$, and $\Delta_0=0.4t$, giving $b_0\simeq-0.178/t$, and take $\mathbf R/a=(51,42)$ and $x=0.5$, so $c=|b_0|+0.5q_R$. The magnetic stiffness follows from the angular curvature of the complete Matsubara determinant in Eq.~\eqref{eqS:cantingSum}. Independently, retarded continuation of the complete lattice Green's function gives the complex resonance poles. Their real parts enter Eq.~\eqref{eqS:spectralStiffness} without fitting. Table~\ref{tabS:fig3Spectra} compares these pole centers and half-widths with the peak energies of the symmetrized electronic density of states $\rho_e(\varepsilon)+\rho_e(-\varepsilon)$ at an impurity site. At the collinear crossing $T_*$, these pole centers give a stiffness $13\%$ above the curvature of the full lattice free energy.

\begin{table}[!htbp]
\caption{Microscopic spectra for $\mathbf R/a=(51,42)$ and $x=0.5$. Pole centers, positive half-widths, and peak energies of $\rho_e(\varepsilon)+\rho_e(-\varepsilon)$ are given in units of $w_R\simeq0.00280t$.}
\label{tabS:fig3Spectra}
\centering
\begin{tabular}{lccc}
\hline\hline
Configuration & $\operatorname{Re}z/w_R$ & $-\operatorname{Im}z/w_R$ & LDOS peak energy/$w_R$\\
\hline
Isolated impurity & $0.415$ & $0.104$ & $0.430$\\
Antiparallel pair & $0.796$ & $0.207$ & $0.824$\\
Parallel pair, upper branch & $1.162$ & $0.351$ & $1.217$\\
\hline\hline
\end{tabular}
\end{table}

All lattice results are converged with respect to momentum-grid refinement and Matsubara frequency cutoff. At the shorter separation $\mathbf R/a=(17,14)$, with the same host and $x=0.5$ ($\eta_R\simeq0.763$), the antiparallel state first loses local stability upon heating at $T\simeq0.33w_R$, while Eq.~\eqref{eqS:spectralStiffness} predicts the same sign change at $T\simeq0.25w_R$.

\section{Proof of the free-energy scaling and consequences}
\label{secS:technicalEstimates}\label{secS:scalingProof}

As the impurities move apart, the hybridization energy $w_R$ vanishes. We establish the scaling law in Eq.~\eqref{eqS:thermalScalingFunction} for the full Matsubara sum and determine how the angular harmonics decay on and off resonance.
The estimates use the finite-range analytic host and the symmetry and nodal conditions in Sec.~\ref{secS:nodalRealizations}. For a fixed host the constants can depend on the host and on specified finite intervals. For the four-mode crossover in Sec.~\ref{secS:symmetricConnection}, we allow the band to vary with $R$ under uniform bounds on the hopping and pairing ranges, bandwidth, and nodal expansion remainders. The nodes stay separated, with $v_{\min}|\mathbf p|\leq E_{\mathbf K_\nu+\mathbf p}\leq v_{\max}|\mathbf p|$ ($0<v_{\min}\leq v_{\max}$) uniformly in fixed nodal neighborhoods and a uniform gap elsewhere. Along the chosen separations $Rq_R$ is bounded above and bounded away from zero. Under these conditions the estimates on the imaginary axis hold with constants independent of $R$ and the host along the sequence. Matrix norms are operator norms.

\subsection{Local and intersite Green's-function estimates}
\label{secS:fourierEstimates}\label{secS:lowFrequencyLimit}

\paragraph{Local response.}
Near each node, states on opposite sides of the Fermi surface contribute with the same sign to $\gamma(\omega)$ but with opposite signs to $b(\omega)$.
The spectral representation in Eq.~\eqref{eqS:spectralGamma} gives
$g(z)=z\int_0^{E_{\max}}\rho_+(\varepsilon)/(\varepsilon^2-z^2)\,d\varepsilon$
and $g(i\omega)=i\gamma(\omega)$.
Near each nondegenerate node the two real coefficients
$\mathbf y=(\xi_{\mathbf k},\Delta_{\mathbf k})$ are analytic local coordinates,
with $E_{\mathbf k}=|\mathbf y|$ and $|\det(\partial\mathbf k/\partial\mathbf y)|=|\det V_\nu|^{-1}$ at the node.
Angular averaging of the analytic Jacobian leaves only even powers of $|\mathbf y|$.
With the extra weight $\xi_{\mathbf k}=y_1$, the angular average is $O(|\mathbf y|^2)$.
Including the radial measure gives
\begin{equation}
\rho_+(\varepsilon)=A\varepsilon+O(\varepsilon^3),\qquad
\rho_\xi(\varepsilon)=\int_{\mathrm{BZ}}\frac{d^2k}{(2\pi)^2}\,
\xi_{\mathbf k}\delta(\varepsilon-E_{\mathbf k})=O(\varepsilon^3).
\label{eqS:weightedSpectralPower}
\end{equation}
Both expansions contain only odd powers. The linear density of states at node $\nu$,
cut off at $\Lambda_\nu$, gives
\[
g_\nu^{\mathrm I}(z)=\frac{z}{4\pi|\det V_\nu|}
\left[\operatorname{Log}(\Lambda_\nu^2-z^2)-\operatorname{Log}(-z^2)\right],
\qquad \operatorname{Im}z>0,
\]
where $\operatorname{Log}$ denotes the principal logarithm. The full spectral integrals give Eq.~\eqref{eqS:generalDiracLocal}
with the analytic linear term absorbed into $\Lambda$, and
\begin{equation}
b(\omega)-b_0=-\omega^2\int_0^{E_{\max}}
\frac{\rho_\xi(\varepsilon)}{\varepsilon^2(\omega^2+\varepsilon^2)}\,d\varepsilon
=O\bigl(\omega^2\ln(\Lambda/\omega)\bigr).
\label{eqS:localRemainders}
\end{equation}

The pole equations for the isolated impurity and the dimer require the local Green's function on the second sheet.
Subtracting $A\varepsilon$ in the spectral integral for $g$ gives a real linear term and a remainder $O[z^3\operatorname{Log}(\Lambda/z)]$, uniformly in a fixed wedge adjoining the positive-energy cut. We absorb the linear term into $\Lambda$ and continue from the upper rim of the cut using
\begin{equation}
\operatorname{Log}_{\mathrm{II}}(-z^2)=\operatorname{Log}(-z^2)-2\pi i,
\qquad \operatorname{Re}z>0,\quad\operatorname{Im}z<0.
\label{eqS:sheetConvention}
\end{equation}
This gives
\begin{equation}
g^{\mathrm{II}}(z)
=Az\left[\operatorname{Log}\left(\frac{\Lambda}{z}\right)+\frac{i\pi}{2}\right]
+O\bigl(z^3\operatorname{Log}(\Lambda/z)\bigr).
\label{eqS:secondSheet}
\end{equation}
The same weighted spectral integral gives
$\tilde b(z)-b_0=z^2\int_0^{E_{\max}}\rho_\xi(\varepsilon)/[\varepsilon^2(\varepsilon^2-z^2)]\,d\varepsilon$.
The continuation of $\tilde b(z)-b_0$ obeys $\tilde b^{\mathrm{II}}(z)-b_0=O[z^2\operatorname{Log}(\Lambda/z)]$ uniformly in this wedge, and is smaller than $g^{\mathrm{II}}(z)$ in the pole equation of Sec.~\ref{secS:localResponse}.

On the imaginary axis, direct differentiation of the scalar spectral integral gives
\begin{equation}
\gamma(\omega)-\omega\gamma'(\omega)
=2\omega^3\int_0^{E_{\max}}\frac{\rho_+(\varepsilon)}{(\omega^2+\varepsilon^2)^2}\,d\varepsilon
=A\omega+O\bigl(\omega^3\ln(\Lambda/\omega)\bigr).
\label{eqS:gammaDerivativeIdentity}
\end{equation}
Thus $\gamma$ increases up to a fixed small $\omega_{\mathrm c}$, whereas
$\gamma(\omega)/\omega$ decreases by Eq.~\eqref{eqS:spectralGamma}.
Using $\gamma(w_R)=q_R$ in Eqs.~\eqref{eqS:generalDiracLocal} and \eqref{eqS:localRemainders} gives
$\gamma(w_Ru)/q_R=u-u\ln u/\ln(\Lambda/w_R)+o(1)=u+o(1)$
and $[b(w_Ru)-b_0]/q_R=o(1)$ uniformly on $0\le u\le U$ for fixed $U$,
since $u\ln u$ extends continuously to zero.

\paragraph{Intersite propagation on the imaginary axis.}
At low frequency, intersite propagation is governed by the linearized Dirac nodes up to an $O(R^{-2})$ band-curvature error, and is suppressed once $\omega$ exceeds the inverse of the shortest nodal transit time $\rho_*=\min_\nu\rho_\nu$ (which grows linearly with $R$). For $0\leq\omega\leq\omega_{\mathrm c}$,
\begin{align}
\|G_{\mathbf R}(i\omega)-G_{\mathbf R}^{\mathrm D}(i\omega)\|&\leq C/R^2,\label{eqS:generalDiracRemainder}\\
\|G_{\mathbf R}(i\omega)\|&\leq\frac{Cq_R}{1+\omega\rho_*}.\label{eqS:generalDiracBound}
\end{align}
To bound band curvature, set $\mathcal R=(i\omega-h)^{-1}$ and
$\mathcal R^{\mathrm D}=(i\omega-h^{\mathrm D})^{-1}$ near a node.
In $\mathcal R-\mathcal R^{\mathrm D}=\mathcal R(h-h^{\mathrm D})\mathcal R^{\mathrm D}$,
the quadratic remainder cancels the two inverse powers of momentum.
Derivatives of order $n$ are bounded by $C_n(\omega+|\mathbf p|)^{-n}$.
The Fourier phase varies on the momentum scale $1/R$.
We split the integral with a smooth partition at $p=|\mathbf p|\sim 1/R$. Since the integrand is bounded, the inner disk contributes at most a constant times its area, $O(R^{-2})$.
Outside it, three integrations by parts along $\widehat{\mathbf R}=\mathbf R/R$ give a bound $CR^{-3}\int_{1/R}^{p_0}p^{-2}\,dp=O(R^{-2})$,
where $p_0$ is the radius of the nodal neighborhood, and terms involving derivatives of the partition at $p\sim 1/R$ obey the same estimate.
The gapped region and the extension of the Dirac kernel outside a smooth nodal cutoff
give arbitrarily high inverse powers of $R$ by repeated integration by parts, establishing Eq.~\eqref{eqS:generalDiracRemainder}.

With $s=\omega\rho_\nu$, the frequency-dependent factors in Eq.~\eqref{eqS:generalDiracKernel} are $sK_j(s)/\rho_\nu$ for $j=0,1$. Both $sK_0(s)$ and $sK_1(s)$ are bounded at zero and decay exponentially at large $s$~\cite{NISTDLMF}. Since $Rq_R$ stays bounded away from zero, the Dirac contribution satisfies the bound in Eq.~\eqref{eqS:generalDiracBound}. Even at $\omega_{\mathrm c}$, the right-hand side is of order $R^{-2}$ and covers the band-curvature error.
At the hybridization energy, $w_R\rho_\nu\to0$ for every node.
Thus $sK_0(s)\to0$ and $sK_1(s)\to1$ uniformly for $s=w_Ru\rho_\nu$, $0\le u\le U$, giving
\begin{equation}
\sup_{0\leq u\leq U}\frac{\|G_{\mathbf R}(iw_Ru)-G_{\mathbf R}(0)\|}{q_R}=o(1).
\label{eqS:generalDiracCompact}
\end{equation}
This establishes the last limit in Eq.~\eqref{eqS:compactResponse}.

\paragraph{Continuation to the dimer poles.}
To locate the poles of the two-impurity $T$ matrix, we continue the intersite Green's function through the positive-energy cut. Fix $0<\phi<\psi<\pi/2$ and put $s=|z|$, with $0<s\le Uw_R$ and $|\arg z|\le\phi$. Compare $G_{\mathbf R}(z)$ with the lattice integral
\[
\widetilde G_{\mathbf R}(z;s)=
-\int_{\mathrm{BZ}}\frac{d^2k}{(2\pi)^2}\,e^{i\mathbf k\cdot\mathbf R}
\frac{z\tau_0+h_{\mathbf k}}{E_{\mathbf k}^2+s^2}.
\]
Both numerators are $z\tau_0+h_{\mathbf k}$. For $E_{\mathbf k}\ge2s$ the inverse denominators differ by at most $Cs^2/E_{\mathbf k}^4$. Since $\|h_{\mathbf k}\|=E_{\mathbf k}$ and the low-energy density of states is $O(E_{\mathbf k})$, the outer integrals differ by $O(s)$.

For $E_{\mathbf k}<2s$, use the analytic nodal coordinates above, with $\mathbf y=r\widehat{\mathbf n}$. Deform the radial interval to the ray $\arg r=-\psi$ and return to $2s$ along a circular arc. This continues the upper-rim value below the cut. The splitting radius can be kept fixed locally in $z$. On this contour $|r^2-z^2|\ge c_0 s^2$, the radial Jacobian is $O(|r|)$, and the Fourier phase is bounded by $e^{CRs}=O(1)$. With numerator $O(s+|r|)$, the deformed inner integral is $O(s)$, as is the comparison integral on the real radius. Thus the continued kernel differs from $\widetilde G_{\mathbf R}(z;s)$ by $O(s)$. The comparison integral preserves the traceless part of $G_{\mathbf R}(is)$ and multiplies the scalar part by $z/(is)$. Equation~\eqref{eqS:generalDiracCompact} and $w_R/q_R\to0$ give
\begin{equation}
\sup_{\substack{0<|z|\le Uw_R\\|\arg z|\le\phi}}
\frac{\|G_{\mathbf R}^{\mathrm{cont}}(z)-G_{\mathbf R}(0)\|}{q_R}
\longrightarrow0.
\label{eqS:continuedIntersite}
\end{equation}

We can now identify which hybridized modes give narrow resonances.
Equations~\eqref{eqS:schurComplement}, \eqref{eqS:secondSheet}, and \eqref{eqS:continuedIntersite}
give $S_\theta(w_Ry)/q_R=yI_4-H_\theta/w_R+o(1)$ uniformly on compact sets in this sector away from zero.
Along any subsequence on which the scaled energies converge, enclose a distinct positive limiting energy $m$
by a circle within the sector that excludes zero and the other limiting energies.
On the circle the limiting determinant is bounded away from zero.
Rouch\'e's theorem therefore gives one zero of the continued determinant per mode approaching $m$,
counting multiplicities. Since the complementary block is invertible throughout the disk,
these zeros of $\det\mathcal M_\theta$ give poles of the full dimer $T$ matrix.

The resolvent identity gives $\operatorname{Im}\mathcal M_\theta(z)>0$ above the cut. At small real $\varepsilon>0$, the site-parity blocks of $\operatorname{Im}\mathcal M_\theta(\varepsilon+i0)$ are given by the energy-shell integrals of $\pi[1\pm\cos(\mathbf k\cdot\mathbf R)]P_+(\mathbf k)$, with $P_+=(\tau_0+h_{\mathbf k}/\varepsilon)/2$ and spin identity understood. Each weight is positive almost everywhere on a closed nodal contour for $\mathbf R\ne0$, and the positive-band spinors span Nambu space around a nondegenerate node. Both blocks are positive definite. The poles therefore lie below the cut, and shrinking the disk gives $z_j/w_R=m+o(1)$. The origin is a logarithmic branch point.

\subsection{Complete frequency sum and the zero-temperature endpoint}
\label{secS:frequencyIntegral}\label{secS:crossingControl}

At fixed $U$, Eq.~\eqref{eqS:truncatedScalingSum} gives the leading contribution from $\omega_n\leq Uw_R$. To determine whether the remaining frequencies contribute on the same scale, we bound $H_R(U)/w_R$ in Eq.~\eqref{eqS:splitSum}. The local spectral integral and the Hermitian real part of $T_i^{-1}$ give
\begin{equation}
\gamma(\omega)\geq\frac{\omega}{\omega^2+E_{\max}^2},\qquad
\|T_i(i\omega)\|=\frac1{\sqrt{\gamma(\omega)^2+[c-|b(\omega)|]^2}}\leq\frac1{\gamma(\omega)}.
\label{eqS:uniformT}
\end{equation}
This bound holds for all orientations and exchange strengths.
For $w_R\ll\omega\ll1/\rho_*$, intersite propagation remains nearly static, but the bound $1/\gamma(\omega)$ on local scattering has already fallen well below $1/q_R$.
For $\omega\rho_*\gg1$, propagation through all nodes is suppressed as well.
Equation~\eqref{eqS:generalDiracLocal} and the bounds on $Rq_R$ place the hybridization energy $w_R$ a factor of order $\ln R$ below the inverse transit time $1/\rho_*$. At both energies, $\gamma(\omega)/\omega$ has the same leading logarithm $A\ln R$. Since $\gamma(w_R)=q_R$, this gives $\rho_*\gamma(1/\rho_*)\sim q_R/w_R$.
Below $1/\rho_*$ use the decrease of $\gamma(\omega)/\omega$,
and above it use the increase of $\gamma(\omega)$ up to $\omega_{\mathrm c}$. Thus
\begin{equation}
\gamma(\omega)\geq\gamma(1/\rho_*)\min\{\omega\rho_*,1\},
\qquad
\frac{\|G_{\mathbf R}(i\omega)\|}{\gamma(\omega)}\leq\frac{C}{u},
\qquad 0<\omega=w_Ru\leq\omega_{\mathrm c},
\label{eqS:uniformPropagation}
\end{equation}
where the factor $1/u$ in the second bound comes from $1/\gamma(\omega)$ below $1/\rho_*$ and from intersite propagation [Eq.~\eqref{eqS:generalDiracBound}] above it.

For $\omega\geq\omega_{\mathrm c}$, $i\omega$ stays at least $\omega_{\mathrm c}$ away from the real spectrum, so $G_{\mathbf R}(i\omega)$ decays exponentially with $R$ in a finite-range host. Shift the periodic momentum integral by $i\lambda\widehat{\mathbf R}$, choosing $\lambda>0$ so that $h_{\mathbf k}$ changes by less than $\omega_{\mathrm c}/2$ in norm throughout the deformation. The resolvent is then bounded by $2/\omega$. Subtracting the on-site term $\tau_0/(i\omega)$, whose Fourier coefficient vanishes for $\mathbf R\ne0$, leaves $(i\omega-h)^{-1}h/(i\omega)$ and yields
\begin{equation}
\|G_{\mathbf R}(i\omega)\|\leq C e^{-\lambda R}/\omega^2,\qquad
\omega\geq\omega_{\mathrm c}.
\label{eqS:fixedFrequencyBound}
\end{equation}
Since $1/\gamma\leq C\omega$ here and $e^{-\lambda R}/w_R\to0$,
the $C/u$ bound holds at all positive frequencies.

A quasiparticle round trip between the impurities contributes the matrix product
$\mathcal X_\theta=T_1G_{\mathbf R}T_2G_{-\mathbf R}$.
For $u\geq U$ with $U$ sufficiently large,
$\|\mathcal X_\theta\|\leq\|G_{\mathbf R}\|^2/\gamma^2\leq C/u^2\leq1/2$.
Whenever $\|\mathcal X_\theta\|\leq1/2$, the four-dimensional trace-log series gives
$|\ln\det(1-\mathcal X_\theta)|\leq8\|\mathcal X_\theta\|$.
Applying this at both angles yields
\begin{equation}
\left|\operatorname{Re}\ln\frac{D_\theta(iw_Ru)}{D_\pi(iw_Ru)}\right|
\leq C/u^2,\qquad u\geq U .
\label{eqS:matrixLogBound}
\end{equation}
The integral of $u^{-2}$ above $U$ is $1/U$.
Keeping the first Matsubara point above $U$ separate and comparing subsequent terms with the integral gives
$\zeta\sum_{u_n>U}u_n^{-2}\leq\zeta/U^2+1/(2\pi U)$.
For bounded $\zeta$ this proves, uniformly in $c$ and $\theta$,
\begin{align}
\limsup_{R\to\infty}\frac1{w_R}\int_{Uw_R}^{\infty}
\left|\operatorname{Re}\ln\frac{D_\theta}{D_\pi}\right|\,d\omega&\leq\frac C U,\label{eqS:physicalIntegralTail}\\
\limsup_{R\to\infty}\frac{T}{w_R}\sum_{\omega_n>Uw_R}
\left|\operatorname{Re}\ln\frac{D_\theta}{D_\pi}\right|&\leq\frac C U.
\label{eqS:physicalTail}
\end{align}
The sum bound gives Eq.~\eqref{eqS:freeEnergyTail}. For any fixed $X>0$ and $|x|\leq X$, the limiting logarithm satisfies
\begin{equation}
\ln\frac{(u^2+m_+^2)(u^2+m_-^2)}{(u^2+m_0^2)^2}
=\frac{2(2\eta-1)\cos^2(\theta/2)}{u^2}+O_X(u^{-4}),
\label{eqS:limitingTail}
\end{equation}
so the sum and integral tails of the limiting logarithm are also $O(U^{-1})$. Section~\ref{secS:finiteTemperatureScaling} combines Eq.~\eqref{eqS:truncatedScalingSum} with the bounds on the microscopic Matsubara tail and the tail of the limiting series.

A mode crossing zero can make the logarithm in the zero-temperature integral singular at $u=0$. To show that the singularity is integrable, we use the eigenvalues $\gamma\pm a_R$ of $\operatorname{Im}\mathcal M_\theta$, each with multiplicity four. They obey
\begin{equation}
\gamma(\omega)\pm a_R(\omega)
=\omega\int_{\mathrm{BZ}}\frac{1\pm\cos(\mathbf k\cdot\mathbf R)}{\omega^2+E_{\mathbf k}^2}\frac{d^2k}{(2\pi)^2}.
\label{eqS:temporalPositive}
\end{equation}
Both site-parity channels in Eq.~\eqref{eqS:temporalPositive} have nonnegative spectral weight.
Hence $(\gamma\pm a_R)/\omega$ decreases with $\omega$. At $u=1$,
$\gamma(w_R)=q_R$ and $a_R(w_R)=o(q_R)$ by Eq.~\eqref{eqS:compactResponse}.
For $0<u\leq1$ this gives
$\gamma(w_Ru)\pm a_R(w_Ru)\geq u[\gamma(w_R)\pm a_R(w_R)]$ and therefore
\begin{equation}
\operatorname{Im}\mathcal M_\theta(iw_Ru)\geq \tfrac12 q_Ru I_8
\label{eqS:matrixAccretivity}
\end{equation}
at large $R$.

To compare different moment orientations without projecting onto the resonant subspace, set $\mathbf S_1=\widehat{\mathbf z}$ and rotate $\mathbf S_2$ about $\widehat{\mathbf y}$.
In a spin basis aligned with $\mathbf S_2$ at site 2, the local blocks are angle-independent and only the intersite blocks vary with $\theta$.
Choose the basis phase so that the rotation on site 2 reads
$W_\theta=e^{i\theta/2}e^{-i\theta\sigma_y/2}=P_y^++e^{i\theta}P_y^-$,
where $P_y^\pm=(1\pm\sigma_y)/2$.
The two intersite blocks acquire $W_\theta$ and $W_\theta^\dagger$, respectively.
Since $P_y^-$ selects one spin and two Nambu amplitudes, each block changes by a matrix of rank at most two.
Thus the difference between the rotated matrices at $\theta$ and $\pi$ has rank at most four
and norm at most $2\|G_{\mathbf R}\|\leq Cq_R$.
Either inverse has norm at most $2/(q_Ru)$ by Eq.~\eqref{eqS:matrixAccretivity}.
Factoring out either matrix leaves a determinant of the identity plus a correction
of rank at most four and norm at most $C/u$. Bounding the ratio and its reciprocal gives
\begin{equation}
\left|\operatorname{Re}\ln\frac{D_\theta(iw_Ru)}{D_\pi(iw_Ru)}\right|
\leq 4\ln(1+C/u),\qquad 0<u\leq1.
\label{eqS:generalCrossingMajorant}
\end{equation}
The integral below $\delta\leq1$ is $O(\delta[1+|\ln\delta|])$.
The $\zeta$-weighted sum obeys the same bound by integrating the decreasing majorant
over the disjoint intervals $[2n\pi\zeta,u_n]$ for $u_n\leq\delta$.

At zero temperature, the positive-frequency expression in Eq.~\eqref{eqS:positiveFrequencyRelative} uses $T\sum_{n\geq0}\to(2\pi)^{-1}\int_0^\infty d\omega$. On $\delta\leq u\leq U$, coefficient convergence is uniform and the midpoint sum with $T/w_R\to0$ tends to the corresponding integral. Equation~\eqref{eqS:generalCrossingMajorant} controls both below $\delta$, and Eqs.~\eqref{eqS:physicalIntegralTail} and~\eqref{eqS:physicalTail} control both above $U$. Taking $R\to\infty$ first, then $\delta\to0$ and $U\to\infty$, proves the microscopic zero-temperature endpoint of Eq.~\eqref{eqS:thermalScalingFunction}, including crossings. The resulting integral for $\Phi_\theta(x;0,\eta)$ is
\begin{equation}
\Phi_\theta(x;0,\eta)=-\frac1{2\pi}\int_0^\infty du\,
\ln\frac{(u^2+m_+^2)(u^2+m_-^2)}{(u^2+m_0^2)^2}.
\label{eqS:physicalIntegral}
\end{equation}
The standard identity
\begin{equation}
\int_0^\infty du\ln\frac{u^2+a^2}{u^2+b^2}=\pi(a-b),\qquad a,b\geq0,
\label{eqS:logIntegral}
\end{equation}
evaluates the integral to $m_0-(m_++m_-)/2$.

\paragraph{Four-mode crossover.}
When $|b_0|\lesssim q_R$ at fixed $x$, intersite propagation can mix both local pairs at leading order, so we retain the full $8\times8$ matrix $\mathcal M_\theta$.
For $\delta\le u\le U$, Eq.~\eqref{eqS:compactResponse} gives $\mathcal M_\theta(iw_Ru)=\mathcal M_\theta(0)+iq_RuI_8+o(q_R)$ uniformly. The inverse of the displayed leading matrix has norm at most $1/(q_Ru)$ because $\mathcal M_\theta(0)$ is Hermitian. The relative perturbation of its determinant therefore tends to zero on this interval. Applying this comparison at $\theta$ and $\pi$ gives the four-mode determinant ratio of Sec.~\ref{secS:symmetricConnection} up to a vanishing error in its logarithm.

At large $u$, the inverse of each local block of the leading matrix has norm at most $1/(q_Ru)$, and the intersite block has norm $q_R$. The scattering product in Eq.~\eqref{eqS:generalConnected} is bounded by $u^{-2}$. The four-mode angular logarithm consequently has an $O(u^{-2})$ tail. Equations~\eqref{eqS:physicalIntegralTail} and~\eqref{eqS:physicalTail} already bound the complete lattice tail for all $c$.

At small $u$ the same rotation gives Eq.~\eqref{eqS:generalCrossingMajorant}
for the four-mode matrix, whose imaginary part is $q_RuI_8$ and whose intersite block has norm $q_R$.
Taking $R\to\infty$ on $\delta\leq u\leq U$ and then sending $\delta\to0$ and $U\to\infty$
gives Eq.~(9) of the main text with error $o(1)$ in the normalized free-energy difference
for bounded $T/w_R$, including zero temperature and mode crossings.

\subsection{Angular minima and curvature}
\label{secS:angularConsequences}

For $\zeta>0$, we determine the preferred orientation by varying $y=\cos^2(\theta/2)$, the squared spin overlap for normal propagation. Apart from an angle-independent positive factor, the partition function from the two quasiparticle modes is
\begin{equation}
Z(y)=\cosh\frac{\sqrt{x^2+(1-\eta)(1-y)}}{\zeta}
+\cosh\frac{\sqrt{\eta y}}{\zeta}.
\label{eqS:angularPartition}
\end{equation}
The series $h(s)=\cosh(\sqrt s/\zeta)=\sum_{n\geq0}s^n/[(2n)!\zeta^{2n}]$ has $h''(s)>0$ for all $s\geq0$. Because the two squared arguments are affine in $y$ with $(1-\eta)^2+\eta^2>0$, $Z(y)$ is strictly convex on $[0,1]$ ($Z''(y)>0$) and is maximal at an endpoint, with $\Phi_\theta(x;\zeta,\eta)=\zeta\ln[Z(0)/Z(y)]$. Taking $\zeta\to0^+$ in the resulting free-energy inequality gives the same endpoint minimum at zero temperature, where additional angles can be degenerate with an endpoint but cannot have lower leading free energy. At any $\zeta>0$ where the collinear states are degenerate [$Z(0)=Z(1)$], strict convexity implies $Z(y)<Z(0)$ for $0<y<1$ and $Z'(0)<0<Z'(1)$, so $\Phi_\theta>\Phi_0=\Phi_\pi$ for all $0<\theta<\pi$ and both collinear orientations have positive curvature, $\partial_\theta^2\Phi_\theta|_{\theta=\pi}=-\zeta Z'(0)/[2Z(0)]>0$ and $\partial_\theta^2\Phi_\theta|_{\theta=0}=\zeta Z'(1)/[2Z(1)]>0$.

To relate the two-mode curvature at $\theta=\pi$ to the microscopic stiffness, we take the scaling limit of the kernel in Eq.~\eqref{eqS:cantingSum}. Write $T_2(\theta)=U(\theta)T_2(0)U(\theta)^\dagger$, with $U(\theta)=e^{-i\theta\sigma_y/2}$. Commutator differentiation gives $\|\partial_\theta T_2\|\leq\|T_2\|$ and $\|\partial_\theta^2T_2\|\leq\|T_2\|$. In the small-product region, differentiating the trace logarithm gives
\begin{equation}
\left|\partial_\theta^2\ln\det(1-\mathcal X_\theta)\right|
\leq C\frac{\|G_{\mathbf R}\|^2}{\gamma^2}.
\label{eqS:curvatureTail}
\end{equation}
The $C/u$ bound on $\|G_{\mathbf R}\|/\gamma$ in Sec.~\ref{secS:frequencyIntegral}
therefore bounds the normalized curvature tail by $C/U$.
To justify differentiating the finite-window limit in Eq.~\eqref{eqS:physicalDeterminantLimit}, we use the angular dependence of the determinant ratio before taking its logarithm.
In the site-2 basis defined by $W_\theta$ in Sec.~\ref{secS:frequencyIntegral}, each of $e^{i\theta}$ and $e^{-i\theta}$
multiplies a matrix of rank at most two, so the determinant contains powers from $-2$ to $2$.
Spin-rotation symmetry makes it even in $\theta$, leaving $D_\theta/D_\pi$ at most quadratic in $\cos\theta$.
The values of the ratio at $\theta=0,\pi/2,\pi$ fix all coefficients, so uniform convergence of the ratio guarantees convergence of its angular derivatives.
At $\theta=\pi$ the ratio is one and its first derivative vanishes, so its second derivative equals that of its logarithm.
At fixed $\zeta>0$, all $u_n\geq\pi\zeta$.
For $\zeta\to0$ or $T=0$, a uniform lower bound $m_0\geq m_*>0$
keeps the scaled antiparallel determinant in Eq.~\eqref{eqS:physicalDeterminantLimit} away from zero.
The matrix expansion in Sec.~\ref{secS:lowFrequencyContribution} then extends the ratio estimate to $u=0$.
This proves Eq.~\eqref{eqS:cantingScaling} from the microscopic derivative kernel.

\subsection{Global maximization over impurity strength}
\label{secS:strengthBounds}\label{secS:globalMaximum}

The dots in Fig.~1(d) of the main text mark the zero-temperature maxima of $\Phi_0$. Consider a fixed host with $b_0\ne0$ and separations with $\eta_R\to\eta<1$. At fixed $\zeta=T/w_R$ and large $R$, the largest free-energy gain of antiparallel over parallel alignment in the full lattice also occurs within the resonance window. The maximum satisfies
\begin{equation}
\lim_{R\to\infty}\frac{\max_{c>0}[\Omega_R(0;\zeta w_R)-\Omega_R(\pi;\zeta w_R)]}{w_R}
=\max_{x\in\mathbb R}\Phi_0(x;\zeta,\eta),
\qquad 0\leq\zeta<\infty.
\label{eqS:thermalMaximum}
\end{equation}
Write $x_R^*=(c_R^*-|b_0|)/q_R$ for the detuning of any microscopic maximizer $c_R^*$. At zero temperature the sum of the two nonnegative parallel mode energies stays constant for $|x|<\sqrt\eta$, while the antiparallel sum grows with $|x|$.
Beyond the crossing the parallel sum grows faster.
Thus $\Phi_0$ peaks where the lower parallel mode reaches zero [Eq.~(7) of the main text],
\begin{equation}
\max_x\Phi_0(x;0,\eta)=1-\sqrt\eta,\qquad
|x_*|=\sqrt\eta,\qquad
|x_R^*|\longrightarrow\sqrt\eta.
\label{eqS:maximum}
\end{equation}
Finite-separation corrections can split the peak heights for $0<\eta<1$. The peaks merge at $\eta=0$. For $\eta=1$, the supremum of $\Phi_0$ is zero and the leading theory gives no positive peak.

Thermal occupation rounds the cusps at the parallel level crossings. For $\zeta>0$ and $0<\eta\leq1$, the slope at the positive crossing follows from Eq.~\eqref{eqS:thermalScalingFunction},
\[
\left.\partial_x\Phi_0\right|_{x=\sqrt\eta}
=\sqrt\eta\,\tanh\frac{1}{2\zeta}
-\frac12\tanh\frac{\sqrt\eta}{\zeta}.
\]
Since $\tanh z/z$ decreases for $z>0$, the slope changes from negative to positive as $\eta$ increases through $1/4$.

Restoring the energy scale $w_R$ in Eq.~\eqref{eqS:thermalMaximum} gives a maximum free-energy gain that falls as $1/(R\ln R)$ for $\eta<1$ and $Rq_R\to\kappa_2>0$ [Sec.~\ref{secS:diracClass}].
The prefactor $(\kappa_2/A)\max_x\Phi_0(x;\zeta,\eta)$ reduces to $\kappa_2(1-\sqrt\eta)/A$ at zero temperature.

\paragraph{Suppression away from resonance.}
For $c=0$ the spin-independent matrix $T_i=-G_{\mathbf0}^{-1}$ gives identical collinear free energies.
As $c\to\infty$ at fixed $R$, the two scattering amplitudes in a round trip each fall as $1/c$,
so the difference is $O_R(c^{-2})$ by the integrable bound on $\|G_{\mathbf R}\|^2$.
We must also exclude a larger peak when $c$ approaches resonance while $|x|$ diverges.

Detuning limits scattering at both sites. Propagation from one impurity followed by scattering at the other has an amplitude bounded by $p=\|T_i\|\|G_{\mathbf R}\|$.
Sections~\ref{secS:fourierEstimates} and \ref{secS:frequencyIntegral} give $up\leq C$ and $\|G_{\mathbf R}\|\leq Cq_R$ at all positive frequencies.
Equation~\eqref{eqS:localRemainders} at low frequency and boundedness of $b$ elsewhere give
$|b(\omega)-b_0|\leq C\omega$.
Since $|x|q_R\leq\bigl|c-|b(\omega)|\bigr|+|b(\omega)-b_0|$, Eq.~\eqref{eqS:uniformT} yields
\[
 |x|p\leq\frac{\|G_{\mathbf R}\|}{q_R}+C\frac{w_R}{q_R}\,up\leq C .
\]
Combining this with $up\leq C$ gives $\|\mathcal X_\theta\|\leq p^2\leq C/(x^2+u^2)$ at all positive frequencies.
For sufficiently large $|x|$ this is at most $1/2$, so the trace-log series gives
\begin{equation}
\left|\operatorname{Re}\ln\frac{D_0(iw_Ru)}{D_\pi(iw_Ru)}\right|
\leq \frac{C}{x^2+u^2}.
\label{eqS:detunedLog}
\end{equation}
By differentiation of Eq.~\eqref{eqS:fermionicLogSum},
$\zeta\sum_{n\geq0}(x^2+u_n^2)^{-1}=\tanh[|x|/(2\zeta)]/(4|x|)$.
The corresponding integral with measure $du/(2\pi)$ gives $1/(4|x|)$. Therefore, for sufficiently large $R$ and $X$,
\begin{equation}
\frac{|\Omega_R(0;T)-\Omega_R(\pi;T)|}{w_R}\leq\frac{C}{|x|},\qquad |x|\geq X.
\label{eqS:strengthRatio}
\end{equation}

For $\eta<1$, Eq.~\eqref{eqS:thermalScalingFunction} gives
$\Phi_0=(1-\eta)/(2|x|)+O(|x|^{-3})+O_\zeta(e^{-|x|/\zeta})$
at large $|x|$, with the exponential term absent at zero temperature.
Thus $\Phi_0$ tends to zero from above and attains a positive maximum $P$ at some finite $x_0$.
Choose $X>|x_0|$ with $C/X<P/2$. For large $R$, the normalized lattice difference at $x_0$
exceeds $P/2$, and $|x|\leq X$ lies entirely in $c>0$ since $b_0\ne0$.
By Eq.~\eqref{eqS:strengthRatio} every global maximum must lie in this interval.

At fixed nonzero separation the difference is continuous in $c$.
The high-frequency tail converges uniformly. At zero temperature the positive weights in
Eq.~\eqref{eqS:temporalPositive} give $\gamma\pm a_R\geq C_R\omega$ near zero,
so the logarithm is locally integrable, uniformly on bounded $c$ intervals.
The lattice maximum is therefore attained.
Uniform convergence on $|x|\leq X$ (Secs.~\ref{secS:finiteTemperatureScaling} and \ref{secS:frequencyIntegral})
gives Eq.~\eqref{eqS:thermalMaximum}, and every limit point of $x_R^*$ maximizes $\Phi_0$.
At zero temperature this gives Eq.~\eqref{eqS:maximum}.

\subsection{Angular dependence at large separation}
\label{secS:angularHarmonics}

A bilinear fit to the collinear free energies predicts that all higher angular harmonics vanish and that the antiparallel stiffness equals the fitted coupling $J(T)$. To test these predictions as the separation increases, write $F_R(\theta)=\Omega_R(\theta;T)-\Omega_R(\pi;T)$ and define the angular harmonics by
\begin{equation}
J_n=\frac{2}{\pi}\int_0^\pi F_R(\theta)\cos(n\theta)\,d\theta,
\qquad n\geq1.
\label{eqS:angularHarmonics}
\end{equation}
Only odd harmonics contribute to the collinear difference, so the fitted coupling is $J(T)=F_R(0)/2=J_1+J_3+\cdots$.
The maximum error of the fit is $\mathcal E_R=\max_{0\leq\theta\leq\pi}|F_R(\theta)-J(T)(1+\cos\theta)|$.
We keep the host fixed and take $T=0$ or hold $\zeta=T/w_R>0$ fixed.

\paragraph{Fixed exchange away from resonance.}
For fixed $c>0$ with $c\ne|b_0|$, $|x|$ grows without bound and the single-impurity $T$ matrix remains bounded on the imaginary axis.
Writing $s_i=\mathbf S_i\cdot\boldsymbol\sigma$ and using $s_i^2=1$ in Eq.~\eqref{eqS:generalTmatrix} gives $T_i=(G_{\mathbf0}+cs_i)(c^2-G_{\mathbf0}^2)^{-1}$.
The coefficient of $s_i$ is $B_\omega=c[c^2-G_{\mathbf0}(i\omega)^2]^{-1}$, with all repeated scattering at one site included.

In the expansion $-\ln D_\theta=\sum_{p\geq1}\operatorname{tr}(\mathcal X_\theta^p)/p$, the $p$th power of $\mathcal X_\theta=T_1G_{\mathbf R}T_2G_{-\mathbf R}$ describes $p$ round trips.
The propagators are spin independent. Cyclicity and $s_i^2=1$ reduce every angle-dependent spin trace to $\operatorname{tr}_{\mathrm s}[(s_1s_2)^j]=2\cos(j\theta)$ with $j\leq p$.
The first possible contribution to $J_n$ thus requires $n$ round trips and comes from the spin-dependent part of every $T_i$.

Each node in Eq.~\eqref{eqS:generalDiracKernel} gives an amplitude of order $1/R$ over a frequency range of order $1/\rho_\nu$, with $\rho_\nu\propto R$.
The exponential decay at large $\omega\rho_\nu$ gives $\int_0^{\omega_{\mathrm c}}\|G_{\mathbf R}^{\mathrm D}\|^2d\omega=O(R^{-3})$. The squared norm of the remainder in Eq.~\eqref{eqS:generalDiracRemainder} integrates to $O(R^{-4})$ on the same interval.
Using Eq.~\eqref{eqS:fixedFrequencyBound} for the remaining frequencies gives
\begin{equation}
\epsilon_R=\sup_{\omega,\theta}\|\mathcal X_\theta\|=O(R^{-2}),
\qquad
\int_0^\infty\sup_\theta\|\mathcal X_\theta\|\,d\omega=O(R^{-3}).
\label{eqS:roundTripBound}
\end{equation}
The second bound also holds with $\int_0^\infty d\omega$ replaced by $2\pi T\sum_{k\geq0}$, since $T\rho_\nu\to0$ for every node.
By Eq.~\eqref{eqS:roundTripBound}, the geometric tail from all $p\geq n+1$ contributes $O(R^{-3})\epsilon_R^n/(1-\epsilon_R)=O(R^{-2n-3})$.
Hence $J_n=O(R^{-2n-1})$ for each fixed $n$. The fit reproduces the entire contribution of a single round trip to $F_R$, so $\mathcal E_R=O(R^{-5})$.
At $T=0$, Eq.~\eqref{eqS:positiveFrequencyRelative} gives
\begin{equation}
J_n=\frac{1}{\pi n}\int_0^\infty
\operatorname{Re}\operatorname{tr}_{\mathrm N}
\left[(B_\omega G_{\mathbf R}B_\omega G_{-\mathbf R})^n\right]\,d\omega
+O(R^{-2n-3}),
\label{eqS:firstRoundTripContribution}
\end{equation}
where the propagators are evaluated at $i\omega$.

\paragraph{Axial pairs away from resonance.}
For the square lattice with $t'=-0.2t$, $\mu=0$, and $\Delta_0=0.4t$, take $\mathbf R/a=(4\ell+1,0)$ and measure $R$ in lattice spacings.
All four nodes have $\rho_\nu=dR$, with $d=[(v_F^{-2}+v_\Delta^{-2})/2]^{1/2}$.
Opposite nodes have phases $+i$ and $-i$, so their scalar terms cancel in Eq.~\eqref{eqS:generalDiracKernel}.
The remaining terms give $G_{\mathbf R}^{\mathrm D}(i\omega)=\mathcal B_*sK_1(s)/R$ with $s=\omega dR$.
The axial sum in Sec.~\ref{secS:diracClass} yields $\mathcal B_*^2=\kappa_2^2\tau_0$, $\kappa_2=4/(\pi\Delta_0\sqrt{101})$, and $|b_R(0)/f_R(0)|\to v_\Delta/v_F=1/10$, so $\eta_R\to1/101$.
At fixed $s$, $B_\omega\to c\tau_0/(c^2-b_0^2)$. Inserting the nodal kernel in Eq.~\eqref{eqS:firstRoundTripContribution} gives
\begin{equation}
J_n=\frac{2}{\pi n d R^{2n+1}}
\left(\frac{c\kappa_2}{c^2-b_0^2}\right)^{2n}
\int_0^\infty [sK_1(s)]^{2n}\,ds
+o(R^{-2n-1}).
\label{eqS:axialHarmonics}
\end{equation}
In this substitution the low-frequency remainder in Eq.~\eqref{eqS:generalDiracRemainder} is subleading, since each term containing it gains at least one power of $1/R$ after frequency integration.
At fixed positive $\zeta$ the spacing $2\pi TdR$ in $s$ tends to zero, giving the same integral.
The integral is positive, so $J_1$ and $J_2$ have nonzero $R^{-3}$ and $R^{-5}$ terms, respectively.
The same powers occur for bilinear and biquadratic exchange in a perturbative treatment of charge-neutral twisted bilayer graphene at zero temperature~\cite{Oriekhov2025Biquadratic}.

The spin rotation in Sec.~\ref{secS:angularConsequences} shows that two angular derivatives increase the bound on the $p$th term by at most a factor of order $p^2$.
The contribution of $p\geq2$ to the stiffness is therefore $O(R^{-5})$.
A single round trip contributes equally to $\mathcal K_R(T)$ and $J(T)$, so $\mathcal K_R(T)/J(T)\to1$ for these axial pairs.

\paragraph{Zero-energy resonance.}
At $c=|b_0|$, intersite propagation and the resonant eigenvalues of $T_i^{-1}$ are both of order $q_R$ at $\omega\sim w_R$.
The expansion in round trips therefore loses its small parameter. We obtain the harmonics directly from the angular free energy in Eq.~\eqref{eqS:thermalScalingFunction}.
The frequency bounds in Sec.~\ref{secS:frequencyIntegral} are uniform in angle, including the integrable bound in Eq.~\eqref{eqS:generalCrossingMajorant} at a zero-energy crossing.
At $x=0$ the two modes in Eq.~\eqref{eqS:scaledResonances} take the same form with opposite angular shifts,
$m_\pm=|\sin[(\theta\pm\theta_c)/2]|$ with $\theta_c=2\arcsin\sqrt{\eta_R}$.

For $\zeta>0$ put $u_k=(2k+1)\pi\zeta$ and $r_k=\exp[-2\operatorname{arsinh}(u_k)]$.
The factors in Eq.~\eqref{eqS:fermionicLogSum} obey $4r_k[u_k^2+\sin^2(\varphi/2)]=1-2r_k\cos\varphi+r_k^2$.
The coefficient of $\cos(n\varphi)$ in the logarithm of the right-hand side is $-2r_k^n/n$.
Adding the contributions from $\varphi=\theta\pm\theta_c$ gives, for each fixed $n\geq1$,
\begin{equation}
\frac{J_n}{w_R}=\cos(n\theta_c)
\begin{cases}
\displaystyle\frac{4\zeta}{n}\sum_{k=0}^\infty r_k^n,&\zeta>0,\\[9pt]
\displaystyle\frac{1}{\pi(n^2-1/4)},&\zeta=0
\end{cases}
+o(1).
\label{eqS:resonantHarmonics}
\end{equation}
The second line follows from Eq.~\eqref{eqS:physicalIntegral} by replacing $\zeta\sum_{k\geq0}$ with $(2\pi)^{-1}\int_0^\infty du$ and using $\int_0^\infty e^{-2n\operatorname{arsinh}u}\,du=2n/(4n^2-1)$.

Since $\cos(4\theta_c)=2\cos^2(2\theta_c)-1$, the larger of $|\cos(2\theta_c)|$ and $|\cos(4\theta_c)|$ is at least $1/2$.
By Eq.~\eqref{eqS:resonantHarmonics}, $\max(|J_2|,|J_4|)/w_R$ is bounded away from zero at any fixed finite $\zeta\geq0$.
Subtracting any $C+B\cos\theta$ leaves both harmonics unchanged.
By Eq.~\eqref{eqS:angularHarmonics}, the maximum error of any such fit is at least $(\pi/4)\max(|J_2|,|J_4|)$.
The collinear fit already gives $\mathcal E_R=O(w_R)$ by Eq.~\eqref{eqS:thermalScalingFunction}.
The part of the interaction that no bilinear exchange can reproduce therefore retains the $1/(R\ln R)$ scale even when $\eta_R$ varies with separation.

\paragraph{Antiparallel stiffness.}
For the axial pairs above, the antiparallel mode energy in units of $w_R$ approaches $10/\sqrt{101}$ at resonance.
The derivative bounds in Sec.~\ref{secS:angularConsequences} thus justify the zero-temperature limit of Eq.~\eqref{eqS:cantingScaling}.
Combining it with the collinear free energy in Eq.~\eqref{eqS:thermalScalingFunction} gives
\begin{equation}
\frac{\mathcal K_R(0)}{w_R}=\frac{\sqrt{1-\eta_R}}{4}+o(1),
\qquad
\frac{J(0)}{w_R}=\frac{\sqrt{1-\eta_R}-\sqrt{\eta_R}}{2}+o(1).
\label{eqS:axialStiffness}
\end{equation}
Thus $F_R(0)/w_R\to9/\sqrt{101}$, yet $\mathcal K_R(0)/J(0)\to5/9$.
For the lattice points in Fig.~3(a),(b) of the main text, we use the full frequency-dependent determinant in the zero-temperature limit of Eq.~\eqref{eqS:positiveFrequencyRelative}. Angular projection gives $J_n$, and the curvature at $\theta=\pi$ gives $\mathcal K_R(0)$.

\bibliography{supplementary_references}